\pdfoutput=1
\documentclass[journal]{IEEEtran}

\usepackage{amsmath,amssymb,amsfonts,bm}
\usepackage{graphicx}
\usepackage{booktabs}
\usepackage{tabularx}
\usepackage{multirow}
\usepackage{cite}
\usepackage{url}
\usepackage{xcolor}
\usepackage{algorithm}
\usepackage{algorithmic}
\usepackage[hidelinks,
  pdftitle={Delay-Doppler-Aware Latent Flow Matching for Time-Varying Underwater Acoustic Channel Generation and Replay},
  pdfauthor={Wenxu Bi, Peng Chen, Xin Hu}]{hyperref}

\begin{document}

\title{Delay--Doppler-Aware Latent Flow Matching for Time-Varying Underwater Acoustic Channel Generation and Replay}

\author{Wenxu~Bi, Peng~Chen, and~Xin~Hu%
\thanks{Wenxu Bi and Peng Chen are with the School of Information Engineering, Chang'an University, Xi'an 710064, China. Xin Hu is with the School of Future Transportation, Chang'an University, Xi'an 710064, China. Corresponding author: Peng Chen. E-mail: Wenxu Bi (2026024009@chd.edu.cn), Peng Chen (pchen@chd.edu.cn), Xin Hu (xinhu@chd.edu.cn).}%
}

\maketitle

\begin{abstract}
Evaluating wideband underwater acoustic (UWA) communication systems and training neural receivers require realistic time-varying channels, yet sea-trial recordings remain costly and scarce. Simultaneously, long multipath delays and rapid sea-surface Doppler shifts make fast, native-resolution impulse-response synthesis challenging. To bridge this gap, we introduce UWA-Flow, a lightweight latent flow-matching framework for generating and replaying doubly-dispersive UWA channels at native resolution. A physics-aware convolutional autoencoder compresses the oversampled delay axis while folding temporal snapshots into expanded latent channels so that temporal coherence stays intact on a compact grid. Operating in this latent space, a linear-path velocity network applies sinusoidal delay conditioning that smoothly anneals toward zero over the sampling trajectory. Early integration steps therefore align static multipath structure, while late steps under Heun integration release fine-grained Doppler fluctuations and reach rapid convergence. An offline calibration step then corrects finite-step statistical drift to enable leak-free, single-sample streaming synthesis. We validate UWA-Flow on continental-shelf and shallow-water sea-trial datasets through record-level cross-validation and a pilot-alias-free time-varying orthogonal frequency-division multiplexing (OFDM) replay receiver under fixed hyperparameters. Across both environments, UWA-Flow rapidly reproduces delay profiles, Doppler spectra, temporal coherence, and average bit error rate at low sampling budgets. Beyond average statistics, our replay analysis links severe-fading bit-error tails to intra-symbol interference, while downstream benchmarks deliver consistent neural channel estimation gains on unseen recordings under scarce measured data.
\end{abstract}


\section{Introduction}
\label{sec:intro}

\IEEEPARstart{U}{nderwater} acoustic (UWA) communication underpins autonomous underwater vehicle (AUV) networking, ocean-bottom observatories, and maritime environmental monitoring~\cite{stojanovic2009underwater}.
Unlike terrestrial radio channels, shallow-water and continental-shelf acoustic links are inherently doubly dispersive. Multipath arrivals from sea-surface and seafloor reflections span tens of milliseconds (hundreds of baseband taps), while surface gravity waves, platform drift, and medium inhomogeneities induce rapid phase fluctuations and broad Doppler spreads~\cite{stojanovic2009underwater,vanwalree2013propagation,zhou2014ofdm}.
Because ocean sea trials are prohibitively expensive and non-repeatable, reliable channel simulators are indispensable for algorithm benchmarking and for training machine-learning-based receivers~\cite{ye2018deepofdm,soltani2019channelnet,honkala2021deeprx}. Such simulators must faithfully reproduce both second-order physical statistics and end-to-end physical-layer metrics, including time-varying orthogonal frequency-division multiplexing (OFDM) bit error rate (BER).

Existing UWA channel modeling approaches fall into three broad paradigms, each exhibiting fundamental limitations.
Physics-based propagation solvers, such as BELLHOP ray tracing~\cite{porter2011bellhop}, synthesize impulse responses from idealized bathymetry, sound-speed profiles, and boundary conditions.
Deterministic and semi-empirical ray models provide physical interpretability, yet omit fine-grained sea-surface dynamic scattering, non-stationary coherence decay, and transducer responses~\cite{qarabaqi2013statistical}.
Measurement replay benchmarks, epitomized by Watermark~\cite{vanwalree2017watermark}, convolve candidate waveforms directly with recorded sea-trial time-varying impulse responses (TVIRs).
Sea-trial replay sets the physical fidelity reference, yet each campaign contains only a finite number of independent recordings (e.g., $60$ recordings in Watermark NCS1).
Resampling stored windows yields zero sample novelty, provides no compact parametric generator, and lacks diverse unseen channel realizations for regularizing deep neural receivers.

Deep generative channel models bridge physical realism and scalable synthesis.
UACC-GAN~\cite{liu2024uaccgan} introduced pixel-space Wasserstein generative adversarial networks with gradient penalty (WGAN-GP)~\cite{gulrajani2017wgangp} on Watermark NCS1, and StableUASim~\cite{li2025stableuasim} applied conditional latent diffusion~\cite{ho2020ddpm,rombach2022ldm} as a surrogate UWA channel simulator.
Complementary approaches include stochastic non-WSSUS replay~\cite{socheleau2011replay}, singular-value decomposition with fixed- or variable-parameter autoregression~\cite{liu2026svdar,liu2026vpar}, and physics-informed attention in PIA-GAN~\cite{zhu2026piagan}.
Four key challenges limit existing generative UWA channel models in wideband communication workflows.
Adversarial generators introduce heavy parameter overhead, temporal distortion, and downstream mismatch. To fit square ResNet-GAN backbones, UACC-GAN originally truncates NCS1 delay from $31.875\text{ ms}$ ($510$ taps) to $16.0\text{ ms}$ ($256$ taps) and downsamples time by $4\times$. That temporal compression restricts the Nyquist Doppler span to $\pm 3.91\text{ Hz}$. Even after adaptation to native $64\times 510$ resolution, WGAN-GP requires $33.10\text{M}$ parameters, produces elevated complex temporal autocorrelation error and high-BER tail collapse, and degrades downstream neural channel estimators (Section~\ref{sec:exp}).
Score-based diffusion models~\cite{ho2020ddpm,song2021ddim,salimans2022vpred} and direct-domain flow matching~\cite{lipman2023cfm,liu2023rectified,tong2024otcfm} impose heavy sampling costs when operating on high-dimensional waveforms. In particular, direct-domain conditional flow matching (CIR-CFM) in native complex CIR space requires hundreds of ODE steps (e.g., $\text{NFE}=256$) and still elevates the late-delay noise floor across $510$-tap power delay profiles (PDPs), as Section~\ref{sec:exp_cv5} verifies.
Meanwhile, standard symmetric latent autoencoders~\cite{rombach2022ldm} compress both time and delay axes without expanding latent channel capacity, creating a severe Doppler bottleneck, while naive time-invariant delay positional concatenation damps high-frequency intra-symbol Doppler dynamics and high-BER fading tails.
Beyond modeling, wideband evaluation demands leak-free record-level isolation, full-tap pilot estimation free of periodic delay aliasing, empirical real-data references, classical statistical replay benchmarks, and downstream validation on unseen neural receivers.

To solve these challenges, we present UWA-Flow, a delay-Doppler-aware latent linear-path CFM framework for native-resolution doubly-dispersive UWA TVIR synthesis and communication replay.
Our main contributions are threefold.
\begin{itemize}
    \item \textbf{Channel-folded latent representation.} We design a compact physics-aware 2D KL-VAE that compresses the oversampled delay axis while folding temporal stride into expanded latent channels, preserving full temporal information capacity, widening temporal receptive fields, and cutting flow inference cost.
    \item \textbf{Flow-time-annealed Delay-FiLM CFM.} We pair linear-path conditional flow matching with flow-time-annealed delay feature-wise linear modulation, second-order Heun integration, and offline-frozen single-sample VP-Decode. This design anchors multipath delay geometry early, releases fine-grained Doppler dynamics near convergence, and supports low-NFE streaming synthesis across sea-trial scenarios.
    \item \textbf{Alias-free replay, ICI attribution, and receiver utility.} We construct a comb-pilot delay-aliasing-free OFDM replay benchmark across continental-shelf and shallow-water sea trials, diagnose joint pilot-and-data intra-symbol ICI as the primary driver of severe-fading tail gaps, and demonstrate consistent sparse-pilot neural channel estimation gains under scarce real data.
\end{itemize}

The remainder of this paper proceeds as follows.
Section~\ref{sec:system} formulates the doubly-dispersive UWA channel model, analyzes OFDM pilot aliasing, and defines the alias-free receiver and evaluation metrics.
Section~\ref{sec:method} details the UWA-Flow architecture, training objective, offline-frozen VP-Decode, and downstream neural channel estimation framework.
Section~\ref{sec:exp} presents the $5$-fold cross-validation results, controlled ablations, cross-scenario transfer, and downstream receiver benchmarks.
Section~\ref{sec:discussion} analyzes physical-layer tail mechanisms and provides architectural selection and design guidelines. Section~\ref{sec:conclusion} concludes the paper.

\section{System Model, Alias-Free OFDM Replay, and Problem Formulation}
\label{sec:system}

\subsection{Doubly-Dispersive UWA TVIR Representation}
\label{sec:tvir_model}

Consider a baseband-equivalent doubly-dispersive UWA channel characterized by its continuous-time TVIR $h(t,\tau)$, where $t$ denotes wall-clock evolution time and $\tau \in [0,\tau_{\max}]$ denotes multipath propagation delay.
In discrete-time sea-trial measurement benchmarks such as Watermark NCS1~\cite{vanwalree2017watermark}, $h(t,\tau)$ is uniformly sampled along time at snapshot rate $f_{s,t} = 1/\Delta t$ and along delay at baseband sampling rate $f_{s,\tau} = 1/\Delta \tau$.
We represent each fixed-duration channel realization as a complex matrix
\begin{equation}
\mathbf{H} \in \mathbb{C}^{T \times D}, \qquad H[m,l] = h(m\Delta t,\, l\Delta\tau),
\label{eq:tvir_matrix}
\end{equation}
where $m \in \{0,\dots,T-1\}$ indexes time snapshots and $l \in \{0,\dots,D-1\}$ indexes delay taps.
For Watermark NCS1, the native baseband parameters are $f_{s,t} = 16000/510 \approx 31.37\text{ Hz}$ ($\Delta t = 31.875\text{ ms}$, unambiguous Doppler span $\nu \in [-15.686, +15.686]\text{ Hz}$), $f_{s,\tau} = 16\text{ kHz}$ ($\Delta\tau = 0.0625\text{ ms}$), and $D = 510$ delay taps (tap-grid support $D\Delta\tau = 31.875\text{ ms}$, last tap coordinate $(D-1)\Delta\tau = 31.8125\text{ ms}$).
We extract native windows of $T = 64$ snapshots (grid duration $T\Delta t = 2.040\text{ s}$, first-to-last snapshot span $2.008\text{ s}$) to obtain full-resolution complex tensors of shape $(T,D) = (64,510)$ without delay truncation or temporal subsampling.

Because UWA path loss varies substantially across sea-trial recordings while multipath delay-Doppler geometry governs relative fading, we explicitly decouple per-window RMS gain from normalized channel shape via
\begin{equation}
g = \sqrt{\frac{1}{TD}\sum_{m=0}^{T-1}\sum_{l=0}^{D-1} |H[m,l]|^2}, \qquad \tilde{\mathbf{H}} = \frac{\mathbf{H}}{g}.
\label{eq:gain_shape}
\end{equation}
Furthermore, any measured TVIR carries an arbitrary global carrier phase $e^{j\phi_0}$ that has no effect on physical power spectra or non-coherent/pilot-assisted OFDM BER.
To prevent the generative model from wasting capacity on an uninformative global phase rotation, we apply deterministic peak-tap phase alignment prior to encoding:
\begin{equation}
\phi_{\mathrm{pk}} = \arg\!\left(\frac{1}{T}\sum_{m=0}^{T-1} \tilde{H}[m, l_{\mathrm{pk}}]\right), \qquad \bar{\mathbf{H}} = \tilde{\mathbf{H}}\, e^{-j\phi_{\mathrm{pk}}},
\label{eq:peak_phase}
\end{equation}
where $l_{\mathrm{pk}} = 16$ corresponds to the $1\text{ ms}$ fixed direct-arrival pre-trigger index of Watermark NCS1. For channels without a fixed pre-trigger, we set $l_{\mathrm{pk}}$ to the training-set mean PDP peak tap.
During synthesis, we multiply each generated normalized shape by an empirical RMS gain $g \sim \hat{p}_{\mathrm{train}}(g)$ drawn strictly from the training split and by a uniform random global phase $e^{j\phi}$ with $\phi \sim \mathcal{U}(0,2\pi)$. This phase randomization restores full physical phase invariance.
For neural processing, we zero-pad each complex matrix along delay from $D=510$ to $D_{\mathrm{pad}}=512$ and stack its real and imaginary parts into a two-channel real tensor $\mathbf{x} = [\Re(\bar{\mathbf{H}}),\,\Im(\bar{\mathbf{H}})] \in \mathbb{R}^{2 \times 64 \times 512}$.

\subsection{Continuous Time-Varying OFDM Replay and Pilot-Aliasing Analysis}
\label{sec:ofdm_replay}

Marginal statistical metrics (such as PDP or Doppler spectra) can miss cross-domain coherence errors that directly affect communication performance.
We therefore evaluate every generated channel inside a closed-loop continuous time-varying QPSK-OFDM physical-layer simulator.
Let $N_{\mathrm{FFT}} = 1024$ ($T_{\mathrm{sym}} = 64\text{ ms}$ useful symbol duration), $N_{\mathrm{CP}} = 512$ ($T_{\mathrm{CP}} = 32\text{ ms} > 31.875\text{ ms}$ to eliminate inter-symbol interference across all $510$ taps), $N_{\mathrm{active}} = 512$ ($8\text{ kHz}$ active bandwidth centered at DC), and $N_{\mathrm{sym}} = 20$ consecutive OFDM symbols ($1.92\text{ s} < 2.008\text{ s}$).
Given the transmitted time-domain waveform $x[n]$ ($n = 0,\dots,N_{\mathrm{sig}}-1$), we compute the noiseless received signal via exact sample-by-sample continuous time-varying convolution:
\begin{equation}
y_{\mathrm{clean}}[n] = \sum_{l=0}^{D-1} h_{\mathrm{interp}}[n, l]\, x[n - l],
\label{eq:tv_conv}
\end{equation}
where $h_{\mathrm{interp}}[n,l]$ linearly interpolates $\mathbf{H}[m,l]$ between adjacent TVIR snapshots at continuous time index $t_n = n f_{s,t}/f_{s,\tau}$, matching Watermark's reference replay filter \texttt{replayfilter.m}~\cite{vanwalree2017watermark} identically across measured and generated channels.

At the transmitter, power-normalized IFFT scaling $\mathbf{x}_s = \mathrm{IFFT}(\mathbf{X}_s)\cdot \alpha$ with $\alpha = N_{\mathrm{FFT}}/\sqrt{N_{\mathrm{active}}}$ maintains unit average time-domain waveform power ($\mathbb{E}[|x[n]|^2]=1$) across the $N_{\mathrm{active}}$ unit-power active subcarriers.
We add complex white Gaussian noise $w[n] \sim \mathcal{CN}(0, \sigma_w^2)$ at fixed signal-to-noise ratios $\text{SNR} \in \{-5, 0, 5, 10, 15, 20, 25\}\text{ dB}$, with noise variance $\sigma_w^2 = P_{\mathrm{ref}} / 10^{\text{SNR}/10}$.
To prevent test-set calibration leakage, we compute the reference received signal power $P_{\mathrm{ref}} = \mathbb{E}_{\mathbf{H} \in \mathcal{D}_{\mathrm{train}}}[\frac{1}{N_{\mathrm{sig}}}\sum_n |y_{\mathrm{clean}}[n]|^2]$ strictly on the training split of each fold.
After CP removal and matched inverse FFT scaling $\mathbf{Y}[s] = \mathrm{FFT}(\mathbf{y}_s)/\alpha$, the received frequency-domain observation on active subcarrier $k$ is $Y[s,k]$, with exact per-subcarrier noise variance $\sigma_f^2 = N_{\mathrm{FFT}}\sigma_w^2/\alpha^2 = \sigma_w^2 (N_{\mathrm{active}}/N_{\mathrm{FFT}})$.

To assess practical pilot-assisted reception, we place comb pilots every $S_p$ active subcarriers to form a pilot index set $\mathcal{P}$ ($|\mathcal{P}| = N_{\mathrm{active}}/S_p$) and a data set $\mathcal{D}$.
The least-squares (LS) pilot channel observation is $\hat{H}_{\mathrm{LS}}[s,k] = Y[s,k]/X[s,k]$ for $k \in \mathcal{P}$.
By the Nyquist--Shannon sampling theorem in the frequency-delay dual domain, uniformly spaced comb pilots with spacing $S_p$ unambiguously support a maximum delay span of
\begin{equation}
L_{\max}(S_p) = \frac{N_{\mathrm{FFT}}}{S_p}\text{ taps.}
\label{eq:nyquist_delay}
\end{equation}
When $S_p = 4$ ($128$ pilots), $L_{\max}(4) = 256 < D = 510$ taps. Consequently, all multipath arrivals beyond $16\text{ ms}$ alias catastrophically back into the $[0,16)\text{ ms}$ delay window.
On Watermark NCS1, this aliasing saturates even the ground-truth measured channel at an artificial $\approx 24.5\%$ BER floor at $25\text{ dB}$ SNR (near uncoded QPSK breakdown), which destroys the discriminative power of pilot-assisted BER evaluation.

To eliminate this periodic delay-aliasing floor without modifying the channel or assuming ideal channel state information (CSI), we deploy a periodicity-alias-free full-support sparse-plus-ridge pilot receiver (DelayEstimator) with $S_p = 2$ ($256$ comb pilots and $256$ data subcarriers) so that the unambiguous delay period reaches $L_{\max}(2) = 512 \ge 510$ taps.
Let $\mathbf{F}_{\mathcal{P}} \in \mathbb{C}^{|\mathcal{P}| \times D}$ and $\mathbf{F}_{\mathcal{D}} \in \mathbb{C}^{|\mathcal{D}| \times D}$ denote the partial DFT matrices evaluated on pilot and data subcarriers across all $D=510$ taps, with entries $[\mathbf{F}_{\mathcal{S}}]_{k,l} = e^{-j 2\pi k l / N_{\mathrm{FFT}}}$.
For each symbol $s$, given pilot vector $\mathbf{y}_p \in \mathbb{C}^{|\mathcal{P}|}$, the receiver first extracts up to $K_s = 8$ dominant sparse multipath components via orthogonal matching pursuit (OMP)~\cite{tropp2007omp,berger2010sparse} with a noise-adaptive stopping threshold ($|\alpha|^2 > \max(10^{-10}\|\mathbf{y}_p\|_2^2,\, 8\sigma_f^2)$). The receiver then accumulates their frequency response $\hat{\mathbf{h}}_{\mathcal{D}}^{\mathrm{sparse}}$ on data subcarriers and updates the pilot residual $\mathbf{r}_p$.
To capture dense diffuse scattering across all $510$ taps without overfitting noise, the receiver interpolates the residual via full-support ridge regression
\begin{align}
\hat{\mathbf{h}}_{\mathcal{D}} &= \hat{\mathbf{h}}_{\mathcal{D}}^{\mathrm{sparse}} + \mathbf{F}_{\mathcal{D}}\!\left(\mathbf{F}_{\mathcal{P}}^{\mathsf{H}}\mathbf{F}_{\mathcal{P}} + \lambda D \mathbf{I}\right)^{-1}\!\mathbf{F}_{\mathcal{P}}^{\mathsf{H}} \mathbf{r}_p \nonumber \\
&= \hat{\mathbf{h}}_{\mathcal{D}}^{\mathrm{sparse}} + \mathbf{W}_{\mathrm{res}} \mathbf{r}_p,
\label{eq:delay_est}
\end{align}
with $\lambda = 0.15$, where we precompute $\mathbf{W}_{\mathrm{res}} = \mathbf{F}_{\mathcal{D}}\mathbf{F}_{\mathcal{P}}^{\mathsf{H}}(\mathbf{F}_{\mathcal{P}}\mathbf{F}_{\mathcal{P}}^{\mathsf{H}} + \lambda D \mathbf{I})^{-1}$ once.
Setting $S_p=2$ eliminates periodic wrap-around aliasing beyond $16\text{ ms}$, while OMP dominant-path extraction and full-support ridge regularization recover the sparse-plus-diffuse channel response across all $510$ taps.
Exhaustive verification across all $510$ noiseless single-tap impulses (worst-case reconstruction RMSE $4.77 \times 10^{-8}$) confirms alias-free recovery of isolated impulses across the full delay support. Under this receiver, real NCS1 $25\text{ dB}$ BER drops from the aliased $24.5\%$ floor to $8.94\%$.
One-tap MMSE equalization $\hat{X}[s,k] = Y[s,k]\hat{H}^*[s,k]/(|\hat{H}[s,k]|^2 + \sigma_f^2)$ ($k \in \mathcal{D}$) then recovers the QPSK bits.

\subsection{Evaluation Metrics and Problem Formulation}
\label{sec:metrics}

Given a held-out test set $\mathcal{D}_{\mathrm{test}}$ of unseen sea-trial recordings and a synthesized set $\mathcal{D}_{\mathrm{gen}}$ produced by a model trained solely on disjoint recordings $\mathcal{D}_{\mathrm{train}}$, we evaluate generative fidelity along four complementary axes:
\begin{enumerate}
    \item Physical Channel Statistics: 1D Wasserstein-1 ($W_1$) distances between ensemble-averaged normalized PDPs ($\text{PDP } W_1$, ms), per-window RMS delay spreads ($\text{DS } W_1$, ms), and normalized Doppler power spectral densities ($\text{Doppler } W_1$, Hz), together with the root-mean-square error of the normalized complex temporal autocorrelation function ($\text{ACF RMSE}$).
    \item Communication-Layer Replay Fidelity: Seven-point mean absolute BER error across $\text{SNR} \in [-5,25]\text{ dB}$ ($\text{BER MAE}$, percentage points, pp), mean per-SNR per-window BER CDF Wasserstein-1 distance ($\text{BER CDF } W_1$), and $25\text{ dB}$ high-BER tail metrics, namely the $90$th-percentile BER ($\text{P90}$) and the fraction of severely degraded windows with $\text{BER} > 10\%$.
    \item Generalization vs.\ Memorization Audit: Median phase-invariant normalized nearest-neighbor distance from generated channels to training windows:
    \begin{equation}
    d_{\mathrm{NN}}(\mathbf{H}, \mathcal{D}_{\mathrm{train}}) = \min_{\mathbf{H}' \in \mathcal{D}_{\mathrm{train}}} \sqrt{1 - \frac{2|\langle \mathbf{H}, \mathbf{H}'\rangle|}{\|\mathbf{H}\|_F^2 + \|\mathbf{H}'\|_F^2}},
    \label{eq:nn_dist}
    \end{equation}
    benchmarked against the unseen real test-to-train median distance $d_{\mathrm{NN}}(\mathcal{D}_{\mathrm{test}}, \mathcal{D}_{\mathrm{train}})$ (whereas training-window resampling trivially has $d_{\mathrm{NN}} = 0$).
    \item Downstream Receiver Utility: Unseen real-channel BER and channel-estimation NMSE of a 2D neural OFDM estimator trained purely on synthetic data (TSTR) or augmented with synthetic data (Real + Syn) compared against Real-Only (Resampling).
\end{enumerate}

\section{Proposed Method: UWA-Flow}
\label{sec:method}

\begin{figure*}[!t]
\centering
\includegraphics[width=0.91\textwidth]{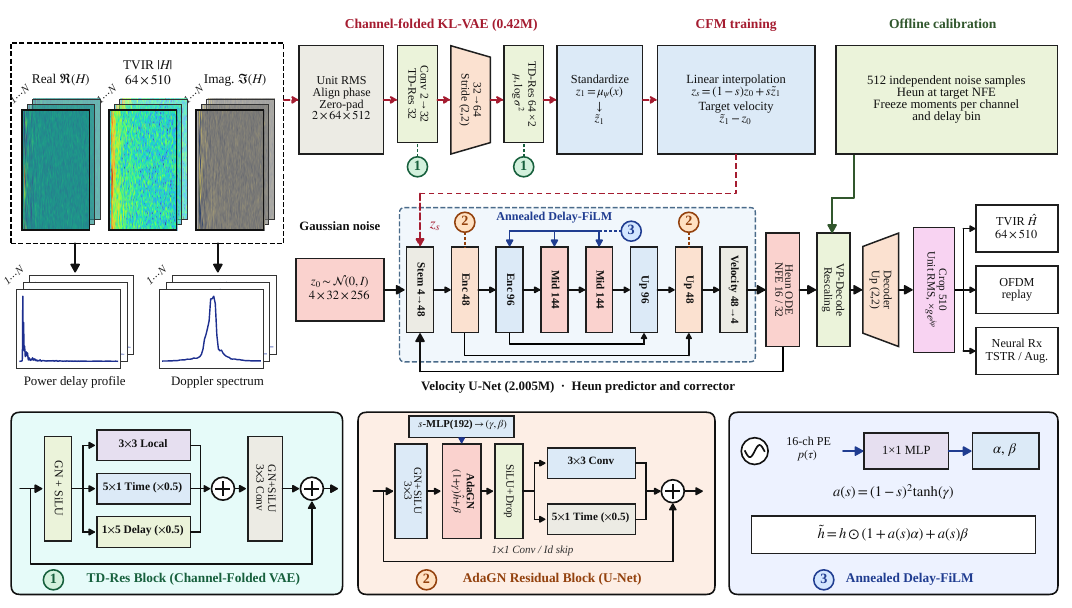}
\caption{UWA-Flow architecture and closed-loop synthesis pipeline (NCS1 dimensions; NOF1 uses $4\times 16\times 256$ latents and $512$ taps).}
\label{fig:arch}
\end{figure*}

UWA-Flow decouples high-resolution complex waveform representation from generative dynamics through a two-stage latent flow-matching design. A channel-folded 2D KL-VAE maps $(2,64,512)$ TVIR tensors onto a compact $(4,32,256)$ latent manifold ($32{,}768$ elements), compressing the $2\times$-oversampled delay axis while folding adjacent temporal snapshots into expanded latent channels to preserve full Doppler capacity. Within this latent space, a linear-path CFM velocity U-Net with flow-time-annealed Delay-FiLM learns straight-line trajectories along independent couplings. An offline-frozen single-sample variance-preserving decoder (VP-Decode) then calibrates finite-step ODE moment shifts.
Fig.~\ref{fig:arch} illustrates the overall architecture and closed-loop evaluation pipeline, and Algorithm~\ref{alg:uwaflow} formalizes the full training and inference procedure.

\subsection{Channel-Folded Delay-Doppler 2D KL-VAE}
\label{sec:vae}

In standard latent diffusion models~\cite{rombach2022ldm}, symmetric strided convolutions compress both spatial axes while keeping channel width fixed.
For a UWA TVIR sampled at $f_{s,t} \approx 31.37\text{ Hz}$ and $f_{s,\tau} = 16\text{ kHz}$ ($2\times$ oversampled relative to the $8\text{ kHz}$ active acoustic passband), naively halving both time and delay at fixed $2$-channel latent width reduces latent dimensionality to $16{,}384$ elements, severely attenuating Doppler dynamics and collapsing OFDM BER fidelity.
By contrast, folding the $2\times$ temporal stride into doubled latent channels ($z=4$, producing a $4\times 32\times 256$ tensor of $32{,}768$ elements) preserves full temporal information capacity on a $2\times$ smaller spatial grid.
This channel-folding representation simultaneously yields $2\times$ wider physical temporal receptive fields inside both the autoencoder and the subsequent velocity U-Net and cuts U-Net feature-map area in half for nearly $2\times$ faster ODE inference.

We construct a lightweight fully convolutional 2D KL-VAE ($0.42\text{M}$ parameters, zero fully connected layers).
The encoder $\mathcal{E}_\psi$ applies a $3\times 3$ stem convolution ($2 \to 32$ channels), a 2D time-delay residual block (TimeDelayResBlock2D), and a strided convolution with stride $(2,2)$ ($32 \to 64$ channels) mapping $(64,512) \to (32,256)$. Two $64$-channel residual blocks, GroupNorm-SiLU, and a $1\times 1$ head then output the $4$-channel latent mean $\boldsymbol{\mu}_z \in \mathbb{R}^{4 \times 32 \times 256}$ and log-variance $\log\boldsymbol{\sigma}_z^2$ (clamped to $[-10,4]$).
The decoder $\mathcal{D}_\phi$ mirrors this structure via $64$-channel residual processing, bilinear upsampling back to $(64,512)$, and $32$-channel refinement to reconstruct $\hat{\mathbf{x}} \in \mathbb{R}^{2 \times 64 \times 512}$.
We train the VAE on each fold's training split over the valid delay support $[0,D)$ by minimizing the physics-aware composite reconstruction objective
\begin{align}
\mathcal{L}_{\mathrm{VAE}} &= \mathcal{L}_{\mathrm{MSE}} + \lambda_{\mathrm{mag}}\mathcal{L}_{\mathrm{logmag}} + \lambda_{\mathrm{dd}}\mathcal{L}_{\mathrm{DD}} \nonumber \\
&\quad + \lambda_{\mathrm{acf}}\mathcal{L}_{\mathrm{ACF}} + \lambda_{\mathrm{freq}}\mathcal{L}_{\mathrm{freq}} \nonumber \\
&\quad + \beta_{\mathrm{KL}}\, D_{\mathrm{KL}}\!\left(q_\psi(\mathbf{z}|\mathbf{x}) \,\|\, \mathcal{N}(\mathbf{0},\mathbf{I})\right),
\label{eq:vae_loss}
\end{align}
where $\mathcal{L}_{\mathrm{MSE}}$ is complex real/imaginary MSE, $\mathcal{L}_{\mathrm{logmag}}$ is $L_1$ loss on $\log(|\hat{\mathbf{H}}|+10^{-3})$ ($\lambda_{\mathrm{mag}}=0.15$) to protect weak late-delay tails, $\mathcal{L}_{\mathrm{DD}}$ is Hann-windowed log delay-Doppler power $L_1$ loss ($\lambda_{\mathrm{dd}}=0.10$), $\mathcal{L}_{\mathrm{ACF}}$ is normalized complex temporal ACF MSE up to lag $16$ ($\lambda_{\mathrm{acf}}=0.50$), $\mathcal{L}_{\mathrm{freq}}$ is active-subcarrier lag-$4$ frequency-difference MSE at $N_{\mathrm{FFT}}=1024$ ($\lambda_{\mathrm{freq}}=0.30$) to preserve OFDM frequency-selectivity gradients, and $\beta_{\mathrm{KL}} = 10^{-5}$.
We train each fold for $50$ epochs (AdamW, learning rate $8\times 10^{-4}$ with cosine decay to $4\times 10^{-5}$).
Across all $5$ cross-validation folds at the fixed final epoch, this channel-folded $2\times$T, $z{=}4$ VAE attains $-25.38 \pm 0.47\text{ dB}$ out-of-sample reconstruction NMSE, outperforming half-capacity $2\times$T, $z{=}2$ ($-11.92 \pm 0.61\text{ dB}$) by $13.46\text{ dB}$ and unfolded $1\times$T, $z{=}2$ ($-23.25 \pm 0.25\text{ dB}$) by $2.13\text{ dB}$ (Section~\ref{sec:exp_ablation}).

\subsection{Flow-Time-Annealed Delay-FiLM Latent Linear-Path CFM}
\label{sec:cfm}

With the fold-specific VAE frozen, we encode all training windows into deterministic latent codes $\mathbf{z}_1 = \mathcal{E}_\psi(\mathbf{x}) \in \mathbb{R}^{4 \times 32 \times 256}$.
Because UWA multipath energy decays non-uniformly with propagation delay $\tau$, different delay bins occupy vastly different dynamic ranges in latent space.
We compute per-(channel, delay-bin) training statistics across all training windows and time snapshots:
\begin{align}
\mu_{\mathrm{tr}}[c,d] &= \mathbb{E}_{n,m}\!\left[z_1^{(n)}[c,m,d]\right], \nonumber \\
\sigma_{\mathrm{tr}}[c,d] &= \mathrm{Std}_{n,m}\!\left(z_1^{(n)}[c,m,d]\right) + \epsilon,
\label{eq:latent_norm}
\end{align}
where $\epsilon = 10^{-5}$, and standardize each training latent tensor as $\tilde{\mathbf{z}}_1 = (\mathbf{z}_1 - \boldsymbol{\mu}_{\mathrm{tr}}) / \boldsymbol{\sigma}_{\mathrm{tr}}$.

To learn a low-curvature generative map from standard Gaussian noise $\mathbf{z}_0 \sim \mathcal{N}(\mathbf{0}, \mathbf{I})$ to the standardized latent data distribution $\tilde{\mathbf{z}}_1$, we adopt independent-coupling linear-path conditional flow matching (Linear-path CFM)~\cite{lipman2023cfm,liu2023rectified}.
To distinguish flow generation time from physical channel evolution time $t$, we denote the flow time variable by $s \in [0,1]$.
Along the conditional straight-line interpolation path
\begin{equation}
\mathbf{z}_s = (1 - s)\mathbf{z}_0 + s\tilde{\mathbf{z}}_1, \qquad s \sim \mathcal{U}(0,1),
\label{eq:ot_path}
\end{equation}
We draw $\mathbf{z}_0$ and $\tilde{\mathbf{z}}_1$ independently to keep training lightweight. This independent coupling gives a time-invariant conditional target velocity $\mathbf{u}_s(\mathbf{z}_s|\mathbf{z}_0,\tilde{\mathbf{z}}_1) = \tilde{\mathbf{z}}_1 - \mathbf{z}_0$.
In CFM, conditioning defines the per-sample training trajectory, and the resulting model operates as an unconditional in-scenario stochastic channel generator.
We train a flow-time-conditioned velocity network $\mathbf{v}_\theta(\mathbf{z}_s, s)$ via the simple, non-adversarial regression objective
\begin{equation}
\mathcal{L}_{\mathrm{CFM}}(\theta) = \mathbb{E}_{s, \mathbf{z}_0, \tilde{\mathbf{z}}_1}\!\left[\left\|\mathbf{v}_\theta(\mathbf{z}_s, s) - (\tilde{\mathbf{z}}_1 - \mathbf{z}_0)\right\|_2^2\right].
\label{eq:cfm_loss}
\end{equation}
Training purely with latent velocity MSE in \eqref{eq:cfm_loss} avoids backpropagating auxiliary waveform losses through the frozen VAE decoder and keeps velocity regression stable and lightweight.

For the velocity backbone (AnnealedDelayUNet), standard 2D convolutional U-Nets enforce translation equivariance along both axes. In UWA TVIRs, short-time evolution $t$ is locally stationary, whereas multipath arrivals along delay $\tau$ occupy distinct absolute positions spanning the direct path, early reflections, and late scattering tail.
Conversely, concatenating static time-constant sinusoidal delay encodings directly at the input stem and output decoder injects a temporal DC bias that damps rapid intra-symbol Doppler fluctuations (Section~\ref{sec:exp_ablation}).
To align macroscopic multipath delay geometry during early flow integration while leaving late fine-grained Doppler refinement completely unconstrained, we introduce flow-time-annealed delay feature-wise linear modulation (Annealed Delay-FiLM).
Specifically, the U-Net stem and output decoder process pure latent features with zero static concatenation, while the deep encoder stage ($\text{enc}_1$) and bottleneck blocks ($\text{mid}_1, \text{mid}_2$) modulate feature maps $\mathbf{h}$ via $16$-channel sinusoidal delay encodings~\cite{vaswani2017attention} $\mathbf{p}(\tau)$:
\begin{align}
\tilde{\mathbf{h}} &= \mathbf{h} \odot \!\left(\mathbf{1} + w(s)\tanh(\gamma)\,\boldsymbol{\alpha}(\tau)\right) \nonumber \\
&\quad + w(s)\tanh(\gamma)\,\boldsymbol{\beta}(\tau),
\label{eq:annealed_film}
\end{align}
where $w(s) = (1 - s)^2$ smoothly anneals delay conditioning from $1$ at $s=0$ to $0$ as $s \to 1$, $\gamma$ is a learnable gate, and a two-layer $1\times 1$ MLP over $\mathbf{p}(\tau)$ produces $[\boldsymbol{\alpha}(\tau), \boldsymbol{\beta}(\tau)]$. Each modulation block initializes its final projection to zero and its gate parameter $\gamma$ to $0.25$.
Built on a compact 2D U-Net~\cite{ronneberger2015unet} ($48$ base channels, $128$-dimensional sinusoidal flow-time embedding projected to $192$ dimensions, $2.005\text{M}$ parameters), the complete UWA-Flow framework totals \textbf{$2.43\text{M}$ training parameters} (including the $0.42\text{M}$ VAE) and \textbf{$2.22\text{M}$ active inference parameters} (velocity U-Net plus $0.21\text{M}$ VAE decoder).
We train the velocity network for $6{,}000$ steps with batch size $32$, AdamW ($\text{lr}=3\times 10^{-4}$, cosine decay to $10^{-5}$, weight decay $10^{-4}$), gradient clipping at $1.0$, and an exponential moving average (EMA, decay $0.99$ for the first $200$ updates and $0.999$ thereafter) of weights $\bar{\theta}$.

At inference time, we pair the linear-path velocity parameterization \eqref{eq:ot_path} with a second-order Heun predictor--corrector ODE integrator to achieve converged sampling at low NFE budgets (Sections~\ref{sec:exp_cv5} and~\ref{sec:exp_ablation}):
\begin{align}
\tilde{\mathbf{z}}_{i+1} &= \mathbf{z}_{s_i} + \Delta s_{\mathrm{ode}}\, \mathbf{v}_{\bar{\theta}}(\mathbf{z}_{s_i}, s_i), \nonumber \\
\mathbf{z}_{s_{i+1}} &= \mathbf{z}_{s_i} + \frac{\Delta s_{\mathrm{ode}}}{2}\!\left[\mathbf{v}_{\bar{\theta}}(\mathbf{z}_{s_i}, s_i) + \mathbf{v}_{\bar{\theta}}(\tilde{\mathbf{z}}_{i+1}, s_{i+1})\right],
\label{eq:heun}
\end{align}
where $N_s = \text{NFE}/2$ Heun steps advance flow time $s_i = i/N_s$ from $0$ to $1$.

\subsection{Offline-Frozen Single-Sample Variance-Preserving Decoding}
\label{sec:vp_decode}

Under finite-step ODE integration (e.g., $\text{NFE}=16$), discretization errors induce per-delay-bin mean drift and variance shrinkage in the terminal latent code $\mathbf{z}_{\mathrm{ode}}$.
To correct these moment shifts under strict single-sample streaming inference, we introduce offline-frozen single-sample variance-preserving decoding (VP-Decode).

After training, we draw a fixed offline calibration pool of $N_{\mathrm{cal}} = 512$ prior noise tensors $\mathbf{z}_0^{\mathrm{cal}} \sim \mathcal{N}(\mathbf{0},\mathbf{I})$ independent of all evaluation seeds and integrate them via \eqref{eq:heun} at the chosen NFE to obtain $\mathbf{z}_{\mathrm{ode}}^{\mathrm{cal}}$.
We then compute and freeze the per-(channel, delay-bin) ODE output moments
\begin{align}
\hat{\mu}_{\mathrm{ode}}[c,d] &= \mathbb{E}_{n,m}\!\left[z_{\mathrm{ode}}^{\mathrm{cal},(n)}[c,m,d]\right], \nonumber \\
\hat{\sigma}_{\mathrm{ode}}[c,d] &= \mathrm{Std}_{n,m}\!\left(z_{\mathrm{ode}}^{\mathrm{cal},(n)}[c,m,d]\right) + \epsilon.
\label{eq:frozen_vp_calib}
\end{align}
At inference time, VP-Decode rescales and decodes each generated latent tensor $\mathbf{z}_{\mathrm{ode}}$ independently:
\begin{equation}
\hat{\mathbf{z}} = \boldsymbol{\sigma}_{\mathrm{tr}} \odot \frac{\mathbf{z}_{\mathrm{ode}} - \hat{\boldsymbol{\mu}}_{\mathrm{ode}}}{\hat{\boldsymbol{\sigma}}_{\mathrm{ode}}} + \boldsymbol{\mu}_{\mathrm{tr}}, \qquad \hat{\mathbf{x}} = \mathcal{D}_\phi(\hat{\mathbf{z}}).
\label{eq:frozen_vp_infer}
\end{equation}
Because \eqref{eq:frozen_vp_infer} is an affine per-sample map, it preserves batch-size-$1$ streaming invariance, adds virtually zero runtime overhead, and accesses no held-out data.
VP-Decode aligns per-(channel, delay-bin) first- and second-order latent marginal moments to stabilize delay-domain energy statistics and tighten cross-fold consistency at negligible compute cost.
After cropping the $2$ padded delay bins to form complex $\hat{\mathbf{H}}_{\mathrm{raw}} \in \mathbb{C}^{64 \times 510}$, we re-normalize to unit RMS, multiply by an empirical training RMS gain $g \sim \hat{p}_{\mathrm{train}}(g)$, and apply a random global phase $e^{j\phi}$ to output the final physical TVIR $\hat{\mathbf{H}}$.

\begin{algorithm}[!t]
\caption{UWA-Flow Training, Calibration and Synthesis}
\label{alg:uwaflow}
\begin{algorithmic}[1]
\REQUIRE Fold training set $\mathcal D_{\rm train}$, window size $T\times D$, phase reference tap $l_{\rm pk}$, target $\mathrm{NFE}\in\{16,32\}$.
\STATE \textbf{Stage I. Train the channel-folded KL-VAE}
\STATE Store window RMS gains in $\hat p_{\rm train}(g)$. Normalize each window and align its phase at $l_{\rm pk}$. Zero-pad to $512$ taps and stack real and imaginary parts to form $x$.
\STATE Train for $50$ epochs with reparameterized samples and \eqref{eq:vae_loss} on valid taps. Freeze the encoder and decoder.
\STATE \textbf{Stage II. Train the Delay-FiLM velocity network}
\STATE Extract posterior means $z_1=\mu_\psi(x)$. Compute training moments per channel and delay bin using \eqref{eq:latent_norm}.
\STATE $\tilde z_1\gets(z_1-\mu_{\rm tr})/\sigma_{\rm tr}$, $\bar\theta\gets\theta$.
\FOR{$k=1,\ldots,6000$}
\STATE Sample a batch of standardized training codes $\tilde z_1$ and independent $z_0\sim\mathcal N(0,I)$ and $s\sim\mathcal U(0,1)$.
\STATE $z_s\gets(1-s)z_0+s\tilde z_1$, $w(s)\gets(1-s)^2$.
\STATE Apply \eqref{eq:annealed_film} and update $\theta$ by minimizing \eqref{eq:cfm_loss} with target velocity $\tilde z_1-z_0$.
\STATE Set $\rho=0.99$ for $k\le200$ and $0.999$ thereafter.
\STATE $\bar\theta\gets\rho\bar\theta+(1-\rho)\theta$.
\ENDFOR
\STATE \textbf{Stage III. Calibrate VP-Decode offline}
\STATE Define $F$ as $\mathrm{NFE}/2$ Heun steps with $v_{\bar\theta}$.
\STATE Apply $F$ to $512$ independent standard Gaussian draws. Compute and freeze $\hat\mu_{\rm ode},\hat\sigma_{\rm ode}$ for this budget via \eqref{eq:frozen_vp_calib}.
\STATE \textbf{Stage IV. Synthesize one TVIR}
\STATE Independently draw $z_0\sim\mathcal N(0,I)$, $g\sim\hat p_{\rm train}$ and $\varphi\sim\mathcal U(0,2\pi)$.
\STATE $\hat z\gets\sigma_{\rm tr}\odot[(F(z_0)-\hat\mu_{\rm ode})/\hat\sigma_{\rm ode}]+\mu_{\rm tr}$.
\STATE Combine both channels of $\mathcal D_\phi(\hat z)$ into a complex matrix and retain the first $D$ taps to obtain $\hat H_{\rm raw}$.
\STATE Return $\hat H=g\,e^{j\varphi}\hat H_{\rm raw}/\mathrm{RMS}(\hat H_{\rm raw})$.
\end{algorithmic}
\end{algorithm}

\subsection{Downstream 2D Neural OFDM Channel Estimation Framework}
\label{sec:neural_rx}

To evaluate practical engineering utility directly, we test whether synthesized channels improve a downstream physical-layer receiver on unseen real sea-trial recordings.
We construct a 2D time-frequency residual convolutional channel estimator (ChannelEstimator2D) inspired by~\cite{soltani2019channelnet,honkala2021deeprx}.

For any channel $\mathbf{H}$ convolved with the OFDM frame \eqref{eq:tv_conv}, let $\mathbf{H}_{\mathrm{true}} \in \mathbb{C}^{N_{\mathrm{sym}} \times N_{\mathrm{active}}}$ denote the true symbol-midpoint frequency response sorted monotonically by signed subcarrier frequency $f \in [-256, +256] \setminus \{0\}$. This frequency ordering ensures physically contiguous neighborhoods for 2D convolutions.
Given noisy pilot LS estimates $\hat{\mathbf{H}}_{\mathrm{LS},p} \in \mathbb{C}^{N_{\mathrm{sym}} \times |\mathcal{P}|}$ at spacing $S_p \in \{2, 4\}$, we construct a $4$-channel input tensor $\mathbf{U} \in \mathbb{R}^{4 \times 20 \times 512}$ by concatenating (i) real and imaginary parts of bilinearly interpolated pilot estimates $\mathcal{I}(\hat{\mathbf{H}}_{\mathrm{LS},p}) / s_H$ (normalized by a fixed train-only RMS scalar $s_H$), (ii) a binary pilot-location mask $\mathbf{M}_p$, and (iii) a broadcast normalized SNR feature $(\text{SNR}-12.5)/10$.
ChannelEstimator2D comprises a $3\times 3$ input projection ($4 \to 64$ channels), six 2D dilated residual blocks (with frequency dilations $\{1,2,4,8,4,1\}$ and temporal dilations $\{1,1,2,2,1,1\}$ to capture multi-scale delay-Doppler correlations), and a zero-initialized residual output head predicting $\hat{\mathbf{H}} = \mathcal{I}(\hat{\mathbf{H}}_{\mathrm{LS},p}) + s_H \Delta\hat{\mathbf{H}}_\omega(\mathbf{U})$.

Because the power-normalized linear FFT defined in Section~\ref{sec:ofdm_replay} preserves i.i.d.\ circularly symmetric complex Gaussian white noise and the pilots are unit-modulus ($|X[s,k]| = 1$), adding fresh complex Gaussian noise $\mathcal{CN}(0,\sigma_f^2)$ directly to the noiseless pilot observations during every training step is mathematically identical to time-domain AWGN injection.
This equivalence allows Real-Only (Resampling) to receive infinite fresh AWGN realizations over the training channels across all $3{,}000$ training steps ($\text{SNR} \sim \mathcal{U}[-2, 27]\text{ dB}$, AdamW $\text{lr}=1.5\times 10^{-3}$). Consequently, any performance difference among Real-Only, pure-synthetic TSTR, and $50/50$ Real + Synthetic augmentation reflects purely the physical quality and diversity of the underlying channel realizations.
We evaluate all trained estimators on unseen real validation recordings using exact time-domain convolution \eqref{eq:tv_conv}, time-domain AWGN, and MMSE equalization.

\section{Experimental Protocol and Results}
\label{sec:exp}

\subsection{Leak-Free 5-Fold Record-Level Protocol and Baselines}
\label{sec:exp_setup}

We conduct all primary generative evaluations on the real-world Watermark NCS1 sea-trial benchmark~\cite{vanwalree2017watermark}, which comprises $60$ doubly-dispersive acoustic recordings (NCS1\_001.mat--NCS1\_060.mat) measured on the Norwegian Continental Shelf.
To eliminate both cross-window data leakage and single-split selection bias, we partition the $60$ recordings via a fresh record-level permutation (seed=2026) into $5$ disjoint folds.
In each fold, $48$ recordings form the training set ($1{,}488$ windows extracted with temporal stride $32$), and the remaining $12$ unseen recordings form the held-out test set ($192$ non-overlapping $64$-snapshot windows).
Across all $5$ folds, we evaluate every single one of the $60$ sea-trial recordings ($960$ unseen test windows in total) out-of-sample exactly once.

We enforce leak-free evaluation across folds through strict training-split isolation. On every fold, we train a fresh channel-folded $2\times$T, $z{=}4$ 2D KL-VAE from scratch on the $48$ training recordings for $50$ fixed epochs. We likewise compute latent normalization statistics $(\boldsymbol{\mu}_{\mathrm{tr}},\boldsymbol{\sigma}_{\mathrm{tr}})$, empirical RMS gain pools $\hat{p}_{\mathrm{train}}(g)$, and OFDM reference signal powers $P_{\mathrm{ref}}$ exclusively on each fold's training split. All models are then evaluated identically at native $64\times 510$ resolution using the alias-free $510$-tap delay-domain sparse-plus-ridge pilot receiver ($S_p=2$, Section~\ref{sec:ofdm_replay}).
Table~\ref{tab:ncs1_setup} summarizes the unified configuration, model complexity, and replay parameters.

We compare six distinct paradigms on the exact same $5$-fold protocol, spanning an empirical real-data reference, two classical statistical replay families, and three deep generative models.
\begin{enumerate}
    \item Real Train$\to$Test (Emp.\ Ref.): We draw $192$ real windows uniformly from each fold's $48$ training recordings. This resampling baseline establishes an empirical real-data reference that reflects finite-sample sea-trial variability between disjoint recordings.
    \item Classical Statistical Replay Baselines (WSSUS Tap-AR(8) and Full-Rank SVD-AR(8))~\cite{socheleau2011replay,liu2026svdar}: We fit both models exclusively on each fold's $48$ training recordings. WSSUS Tap-AR(8) fits an independent order-$8$ complex AR process per delay tap across all $510$ taps ($100\%$ marginal energy, ignoring cross-tap correlation). SVD-AR(8) extracts orthogonal delay modes via SVD before fitting complex AR(8) dynamics. We evaluate truncated low-rank ($r=64$, $73.0\%$ energy), $r=256$ ($99.8\%$ energy), and full-rank $r=510$ ($100\%$ energy), and restore empirical training RMS gains.
    \item UWA-Flow (Proposed, $2.43\text{M}$ train / $2.22\text{M}$ infer): Fold-specific channel-folded $2\times$T, $z{=}4$ VAE ($0.42\text{M}$, decoder $0.21\text{M}$) + AnnealedDelayUNet ($2.005\text{M}$) trained for $6{,}000$ steps via independent-coupling pure latent linear-path CFM \eqref{eq:cfm_loss}. We evaluate UWA-Flow with offline-frozen single-sample VP-Decode across $\text{NFE} \in \{4,8,16,32\}$, alongside a w/o VP-Decode ablation at $\text{NFE}=16$ and a Heun vs.\ Euler solver ablation at $\text{NFE} \in \{16,32\}$.
    \item CIR-CFM (Direct CIR-Domain, $0.62\text{M}$): A gain-conditioned complex velocity U-Net operating directly on native $(64,510)$ CIR tensors without VAE compression, trained for $6{,}000$ steps and integrated with Heun ODE at $\text{NFE} \in \{16,64,256\}$.
    \item UACC-GAN (Adapted $64\times 510$, $33.10\text{M}$ train / $28.20\text{M}$ infer): Official ResBlock WGAN-GP architecture from~\cite{liu2024uaccgan} adapted cleanly to native $64\times 510$ resolution ($28.20\text{M}$ generator, $4.90\text{M}$ critic), trained for $3{,}000$ generator steps ($n_{\mathrm{critic}}=5$, $\sim 55\text{ min/fold}$) and evaluated at $\text{NFE}=1$.
\end{enumerate}

\begin{table}[!t]
\centering
\caption{Experimental Setup on Watermark NCS1}
\label{tab:ncs1_setup}
\footnotesize
\renewcommand{\arraystretch}{1.15}
\setlength{\tabcolsep}{5pt}
\begin{tabularx}{\columnwidth}{@{}l >{\raggedright\arraybackslash}X@{}}
\toprule
\textbf{Parameter} & \textbf{Setting} \\
\midrule
Dataset & Watermark NCS1 ($60$ sea-trial records) \\
TVIR Window & $(2, 64, 510)$, $2.04\text{ s}\times 31.875\text{ ms}$ \\
5-Fold Record CV & $48$ train ($1{,}488$ win.) / $12$ test ($192$ win.) \\
VAE Latent & $(4, 32, 256)$ ($2{\times}\text{T}$, $z{=}4$), $0.42\text{M}$ \\
\textbf{UWA-Flow (Ours)} & Annealed Delay-FiLM UNet ($2.43\text{M}$ / $2.22\text{M}$ infer.), $6\text{k}$ steps \\
Baselines & Tap-AR(8), SVD-AR(8), UACC-GAN ($33.1\text{M}$), CIR-CFM ($0.62\text{M}$) \\
OFDM Replay & QPSK, $32\text{ ms}$ CP, $510$-tap pilot est.\ ($S_p{=}2$, $\lambda{=}0.15$) \\
\bottomrule
\end{tabularx}
\end{table}

\subsection{5-Fold Cross-Validation Main Results}
\label{sec:exp_cv5}

\begin{figure*}[!t]
\centering
\includegraphics[width=0.85\textwidth]{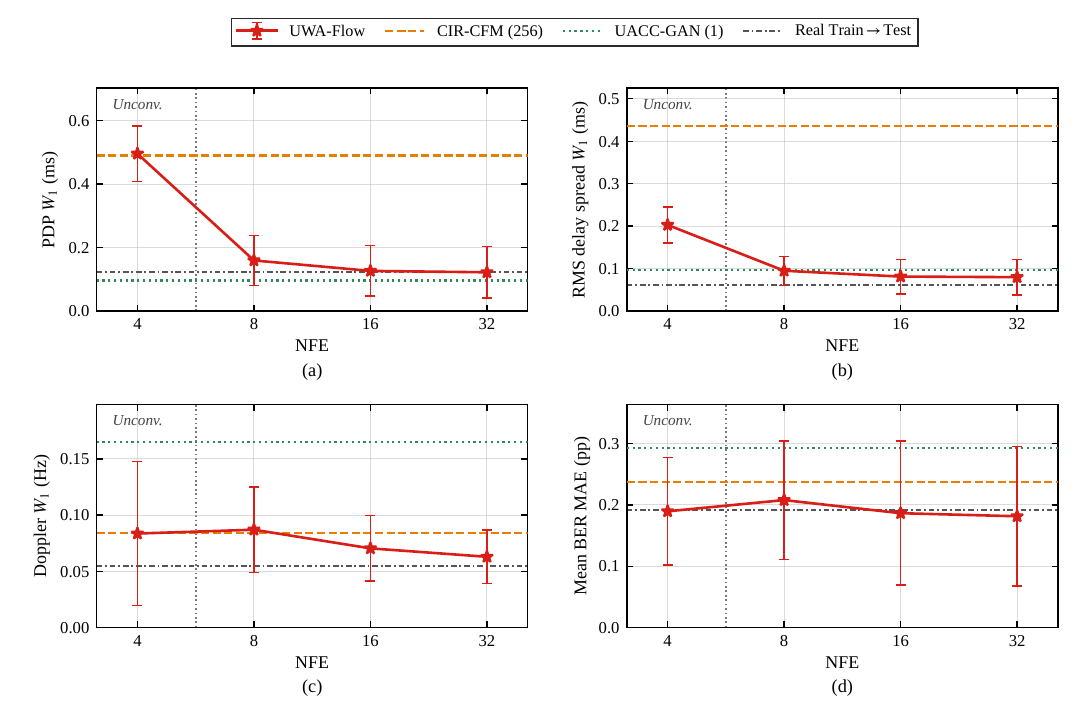}
\caption{NFE efficiency on Watermark NCS1 across 5-fold cross-validation.}
\label{fig:nfe}
\end{figure*}

\begin{figure*}[!t]
\centering
\includegraphics[width=0.86\textwidth]{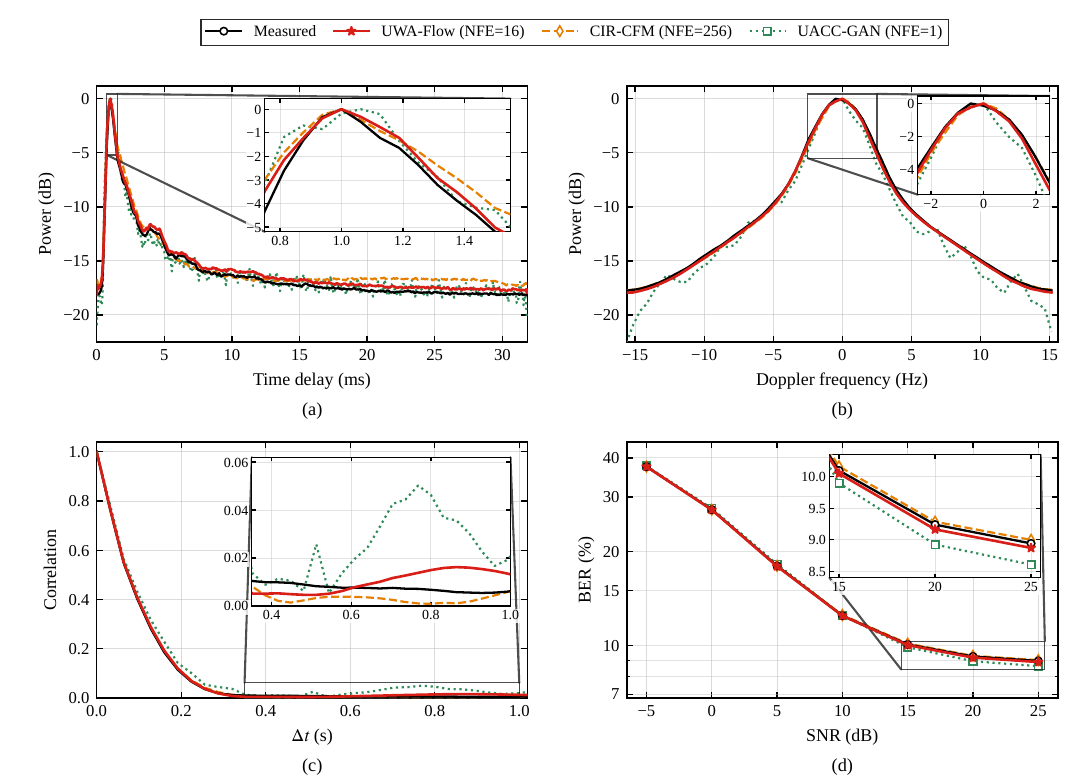}
\caption{Physical channel statistics and continuous time-varying OFDM BER on Watermark NCS1: (a)~PDP, (b)~Doppler PSD, (c)~normalized $|\mathrm{ACF}|$, and (d)~Pilot-LS MMSE BER.}
\label{fig:physics_ofdm}
\end{figure*}

\begin{figure*}[!t]
\centering
\includegraphics[width=0.82\textwidth]{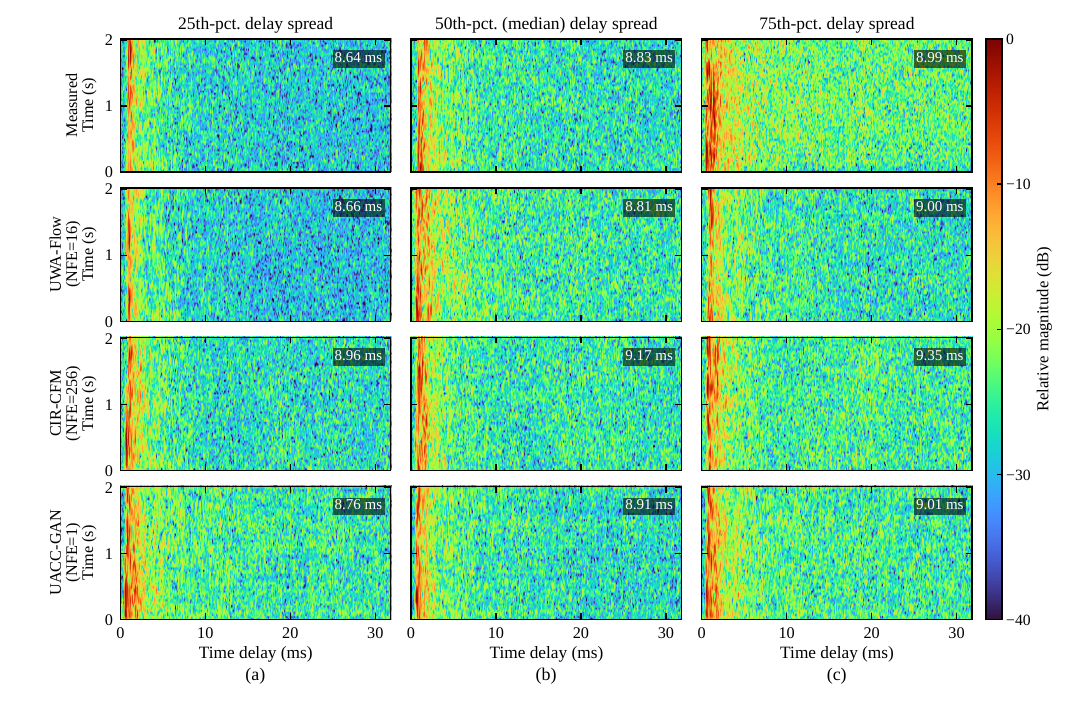}
\caption{Quartile-stratified TVIR realizations on Watermark NCS1 test windows.}
\label{fig:cir_gallery}
\end{figure*}

\begin{figure*}[!t]
\centering
\includegraphics[width=0.87\textwidth]{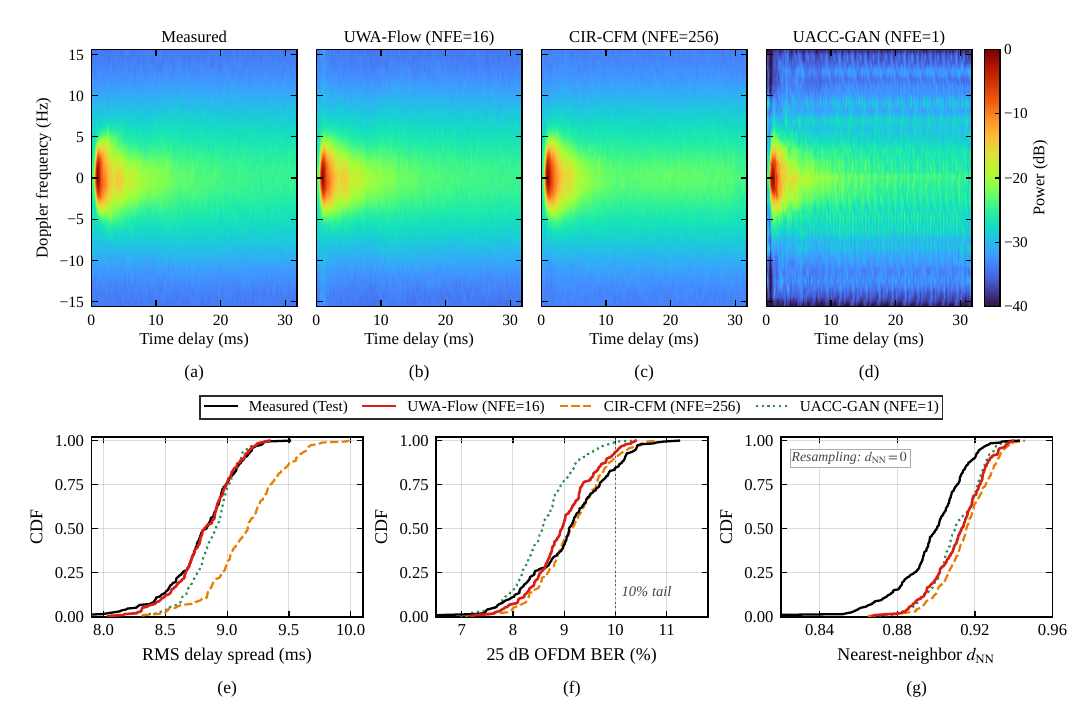}
\caption{Delay-Doppler scattering functions $S(\tau,\nu)$ (a)--(d) and empirical CDFs of (e)~RMS delay spread, (f)~$25\text{ dB}$ BER, and (g)~$d_{\mathrm{NN}}$ on Watermark NCS1.}
\label{fig:scattering_cdf}
\end{figure*}

Table~\ref{tab:ncs1_cv5_main} reports the complete $5$-fold cross-validation metrics (Mean $\pm$ Std across all $60$ recordings), Table~\ref{tab:ncs1_cv5_ber_snr} details the per-SNR QPSK-OFDM BER curves from $-5$ to $25\text{ dB}$, and Figs.~\ref{fig:nfe}--\ref{fig:scattering_cdf} visualize the NFE efficiency curves, physical spectra, quantile-stratified TVIR realizations, 2D delay-Doppler scattering functions, and empirical distribution CDFs.
Across all $5$ folds, the fold-independent channel-folded VAE attains $-25.38 \pm 0.47\text{ dB}$ out-of-sample reconstruction NMSE. This fidelity confirms high-accuracy complex multipath compression on a compact $(4,32,256)$ latent grid.
Five primary findings emerge from the $5$-fold benchmark.

\begin{table*}[!t]
\centering
\caption{5-Fold Cross-Validation Comparison on Watermark NCS1 (Mean $\pm$ Std)}
\label{tab:ncs1_cv5_main}
\renewcommand{\arraystretch}{1.13}
\setlength{\tabcolsep}{2.9pt}
\resizebox{\textwidth}{!}{%
\begin{tabular}{lcccccccccccc}
\toprule
\textbf{Method} & \textbf{Params} & \textbf{NFE} & \textbf{E2E} & \textbf{PDP $W_1$} & \textbf{DS $W_1$} & \textbf{Doppler $W_1$} & \textbf{ACF} & \textbf{BER MAE} & \textbf{CDF $W_1$} & \textbf{25dB / P90} & \textbf{$>$10\%} & \textbf{NN} \\
 & (Train[Inf.]) & & (ms) & (ms) $\downarrow$ & (ms) $\downarrow$ & (Hz) $\downarrow$ & RMSE $\downarrow$ & (pp) $\downarrow$ & $\downarrow$ & (\%) & (\%) & (Med.) \\
\midrule
\textbf{Real NCS1 Test (GT)} & -- & -- & -- & -- & -- & -- & -- & -- & -- & \textbf{8.94 / 10.11} & \textbf{13.3} & \textit{0.900} \\
\textit{Real Train$\to$Test (Emp.\ Ref.)} & -- & -- & -- & \textit{0.122$\pm$0.053} & \textit{0.061$\pm$0.017} & \textit{0.055$\pm$0.013} & \textit{0.0120} & \textit{0.192$\pm$0.084} & \textit{0.0025} & \textit{8.98 / 10.18} & \textit{14.0} & -- \\
\midrule
WSSUS Tap-AR(8) (100\% En.) & Stat.(CPU) & -- & 9.2\textsuperscript{*} & 0.158$\pm$0.128 & 0.199$\pm$0.030 & 0.064$\pm$0.032 & 0.0164 & 2.389$\pm$0.189 & 0.0245 & 8.83 / 9.47 & 1.1 & 0.947 \\
SVD-AR(4) ($r{=}64$, 73\%)~\cite{liu2026svdar} & Stat.(CPU) & -- & 2.2\textsuperscript{*} & 3.642$\pm$0.122 & 3.448$\pm$0.080 & 0.580$\pm$0.055 & 0.0479 & 1.419$\pm$0.208 & 0.0144 & 6.68 / 7.31 & 0.0 & 0.895 \\
SVD-AR(8) ($r{=}510$, Full)~\cite{liu2026svdar} & Stat.(CPU) & -- & 9.3\textsuperscript{*} & 0.241$\pm$0.130 & 0.165$\pm$0.041 & 0.072$\pm$0.045 & 0.0162 & 0.459$\pm$0.229 & 0.0055 & 9.56 / 10.15 & 18.1 & 0.910 \\
\midrule
UACC-GAN~\cite{liu2024uaccgan} & 33.10M [28.20M] & 1 & 1.23 & \textbf{0.096$\pm$0.046} & 0.097$\pm$0.013 & 0.165$\pm$0.071 & 0.0331 & 0.293$\pm$0.065 & 0.0042 & 8.61 / 9.35 & 0.7 & 0.909 \\
\midrule
CIR-CFM (Direct) & 0.62M [0.62M] & 16  & 26.0  & 0.834$\pm$0.059 & 0.593$\pm$0.035 & 0.156$\pm$0.049 & 0.0143 & 0.336$\pm$0.222 & 0.0040 & 9.35 / 10.17 & 15.9 & -- \\
CIR-CFM (Direct) & 0.62M [0.62M] & 64  & 104.0 & 0.480$\pm$0.077 & 0.433$\pm$0.046 & 0.083$\pm$0.028 & \textbf{0.0147} & 0.230$\pm$0.140 & \textbf{0.0031} & 8.99 / 9.81 & 6.0 & -- \\
CIR-CFM (Direct) & 0.62M [0.62M] & 256 & 415.2 & 0.490$\pm$0.088 & 0.437$\pm$0.048 & 0.084$\pm$0.029 & \textbf{0.0147} & 0.237$\pm$0.144 & \textbf{0.0031} & 9.00 / \textbf{9.82} & \textbf{6.6} & 0.912 \\
\midrule
\textbf{UWA-Flow (Ours)} & \textbf{2.43M [2.22M]} & 4  & 8.1  & 0.496$\pm$0.088 & 0.203$\pm$0.042 & 0.084$\pm$0.064 & 0.0199 & 0.190$\pm$0.088 & 0.0040 & 8.99 / 9.60 & 4.4 & 0.911 \\
\textbf{UWA-Flow (Ours)} & \textbf{2.43M [2.22M]} & 8  & 12.0 & 0.159$\pm$0.079 & 0.095$\pm$0.034 & 0.087$\pm$0.038 & 0.0156 & 0.208$\pm$0.097 & 0.0036 & 8.79 / 9.58 & 2.6 & 0.910 \\
\textbf{UWA-Flow (Ours)} & \textbf{2.43M [2.22M]} & \textbf{16} & \textbf{19.9} & 0.126$\pm$0.079 & 0.081$\pm$0.041 & 0.070$\pm$0.029 & 0.0154 & 0.186$\pm$0.117 & 0.0034 & 8.87 / 9.71 & 4.5 & 0.911 \\
\textbf{UWA-Flow (Ours)} & \textbf{2.43M [2.22M]} & \textbf{32} & 35.7 & 0.122$\pm$0.081 & \textbf{0.080$\pm$0.042} & \textbf{0.063$\pm$0.024} & 0.0151 & \textbf{0.181$\pm$0.114} & 0.0033 & \textbf{8.92} / 9.76 & 5.2 & 0.911 \\
\quad w/o VP-Decode & 2.43M [2.22M] & 16 & 19.9 & 0.205$\pm$0.085 & 0.105$\pm$0.047 & 0.068$\pm$0.028 & 0.0154 & 0.168$\pm$0.127 & 0.0032 & 8.93 / 9.77 & 5.3 & 0.910 \\
\bottomrule
\multicolumn{13}{l}{\footnotesize \textsuperscript{*} CPU single-core latency (no neural params/NFE). Deep E2E latency: RTX 2080 Ti, FP32, warmed-up, batch $32$ ($16$ for CIR-CFM), incl.\ VP-Decode/VAE.}
\end{tabular}}
\end{table*}

\begin{table*}[!t]
\centering
\caption{Per-SNR Time-Varying QPSK-OFDM BER (\%) on Watermark NCS1 (Mean $\pm$ Std)}
\label{tab:ncs1_cv5_ber_snr}
\renewcommand{\arraystretch}{1.14}
\setlength{\tabcolsep}{4.2pt}
\begin{tabular}{lcccccccc}
\toprule
\textbf{Method} & \textbf{NFE} & \textbf{$-5$ dB} & \textbf{$0$ dB} & \textbf{$5$ dB} & \textbf{$10$ dB} & \textbf{$15$ dB} & \textbf{$20$ dB} & \textbf{$25$ dB} \\
\midrule
\textbf{Real NCS1 Test (GT)} & -- & \textbf{37.50$\pm$0.23} & \textbf{27.31$\pm$0.30} & \textbf{18.03$\pm$0.25} & \textbf{12.49$\pm$0.22} & \textbf{10.10$\pm$0.17} & \textbf{9.24$\pm$0.16} & \textbf{8.94$\pm$0.16} \\
\textit{Real Train$\to$Test (Emp.\ Ref.)} & -- & \textit{37.48$\pm$0.10} & \textit{27.27$\pm$0.11} & \textit{18.01$\pm$0.09} & \textit{12.52$\pm$0.06} & \textit{10.11$\pm$0.04} & \textit{9.26$\pm$0.04} & \textit{8.98$\pm$0.03} \\
\midrule
UACC-GAN~\cite{liu2024uaccgan} & 1   & 37.68$\pm$0.10 & 27.57$\pm$0.17 & 18.26$\pm$0.18 & 12.51$\pm$0.18 & 9.90$\pm$0.19 & 8.93$\pm$0.19 & 8.61$\pm$0.19 \\
CIR-CFM (Direct)            & 256 & 37.51$\pm$0.08 & 27.28$\pm$0.12 & 18.04$\pm$0.16 & 12.55$\pm$0.15 & 10.16$\pm$0.14 & 9.29$\pm$0.13 & 9.00$\pm$0.13 \\
\midrule
\textbf{UWA-Flow (Ours)}    & \textbf{16} & \textbf{37.51$\pm$0.06} & \textbf{27.27$\pm$0.10} & \textbf{17.98$\pm$0.08} & \textbf{12.48$\pm$0.10} & \textbf{10.05$\pm$0.09} & \textbf{9.17$\pm$0.08} & \textbf{8.87$\pm$0.08} \\
\textbf{UWA-Flow (Ours)}    & \textbf{32} & \textbf{37.54$\pm$0.06} & \textbf{27.27$\pm$0.09} & \textbf{18.02$\pm$0.07} & \textbf{12.52$\pm$0.08} & \textbf{10.09$\pm$0.07} & \textbf{9.22$\pm$0.07} & \textbf{8.92$\pm$0.07} \\
\bottomrule
\end{tabular}
\end{table*}

\textbf{Low-NFE joint convergence.} Table~\ref{tab:ncs1_cv5_main} and Fig.~\ref{fig:nfe} show that UWA-Flow reaches joint convergence across delay, Doppler, temporal coherence, and OFDM BER at low sampling budgets.
At $\text{NFE}=16$, end-to-end synthesis (including VP-Decode and VAE decoding) takes $19.9\text{ ms/ch}$ at batch size $32$ and $99.3\text{ ms/ch}$ at batch size $1$ ($20.5\times$ faster than the $2.04\text{ s}$ physical window). At this budget, UWA-Flow already attains $0.126\text{ ms}$ PDP $W_1$, $0.081\text{ ms}$ delay-spread $W_1$, $0.070\text{ Hz}$ Doppler $W_1$, $0.0154$ ACF RMSE, $0.186\text{ pp}$ BER MAE, and $0.0034$ BER CDF $W_1$.
At $\text{NFE}=32$ ($35.7\text{ ms/ch}$ batched), UWA-Flow matches the empirical Real Train$\to$Test reference on PDP ($0.122\text{ ms}$) and surpasses it on BER MAE ($0.181$ vs.\ $0.192\text{ pp}$). Under this setting, UWA-Flow attains $0.080\text{ ms}$ delay spread, $0.063\text{ Hz}$ Doppler, $0.0151$ ACF RMSE, and $8.92\%$ BER at $25\text{ dB}$ (ground truth $8.94\%$, with every SNR point in Table~\ref{tab:ncs1_cv5_ber_snr} within $0.04\text{ pp}$).
Across the NFE sweep in Fig.~\ref{fig:nfe}, $\text{NFE}=16$ and $\text{NFE}=32$ form the converged operating regime where delay, Doppler, and BER metrics align jointly, whereas $\text{NFE}=4$ ($2$ Heun steps) lies in an under-discretized delay regime where coarse ODE integration inflates PDP and delay-spread errors ($0.496$ and $0.203\text{ ms}$).

\textbf{Latent vs.\ direct-domain flow matching.} Comparing UWA-Flow ($2.43\text{M}$ train / $2.22\text{M}$ infer, channel-folded latent space) against direct-domain CIR-CFM ($0.62\text{M}$, direct CIR space) highlights the efficiency and delay-fidelity advantages of latent flow matching.
At matched $\text{NFE}=16$, UWA-Flow is $1.31\times$ faster ($19.9$ vs.\ $26.0\text{ ms/ch}$ batched) and improves over direct CIR-domain generation by $6.6\times$ on PDP ($0.126$ vs.\ $0.834\text{ ms}$), $7.3\times$ on delay spread ($0.081$ vs.\ $0.593\text{ ms}$), $2.23\times$ on Doppler ($0.070$ vs.\ $0.156\text{ Hz}$), and $1.81\times$ on BER MAE ($0.186$ vs.\ $0.336\text{ pp}$).
Comparing each model at its converged operating point, CIR-CFM at $\text{NFE}=256$ requires $415.2\text{ ms/ch}$ batched and $1915.7\text{ ms/ch}$ at batch size $1$ ($20.9\times$ and $19.3\times$ slower than UWA-Flow at $\text{NFE}=16$, and $11.6\times$ slower batched than UWA-Flow at $\text{NFE}=32$, $35.7\text{ ms/ch}$). Even against converged $\text{NFE}=256$ CIR-CFM, UWA-Flow at $\text{NFE}=16$ achieves $3.9\times$ lower PDP error ($0.126$ vs.\ $0.490\text{ ms}$), $5.4\times$ lower delay-spread error ($0.081$ vs.\ $0.437\text{ ms}$), $1.20\times$ lower Doppler error ($0.070$ vs.\ $0.084\text{ Hz}$), and lower BER MAE ($0.186$ vs.\ $0.237\text{ pp}$).
Fig.~\ref{fig:physics_ofdm}(a) reveals the cause. Direct-domain CIR-CFM introduces a persistent $+1.5\text{ dB}$ noise-floor elevation across the $15\text{--}31\text{ ms}$ late scattering tail and shifts its RMS delay spread upward by $+0.32\text{--}0.36\text{ ms}$ across all quartiles (Row 3 of Fig.~\ref{fig:cir_gallery} and Fig.~\ref{fig:scattering_cdf}(e)).
UWA-Flow matches CIR-CFM's complex ACF fidelity closely ($0.0151$ vs.\ $0.0147$) while avoiding late-delay floor elevation at $19.3\text{--}20.9\times$ lower converged synthesis latency.

\textbf{Comparison with adapted UACC-GAN.} Relative to adapted UACC-GAN, UWA-Flow cuts total training parameters by $13.6\times$ ($2.43\text{M}$ vs.\ $33.10\text{M}$), active inference parameters by $12.7\times$ ($2.22\text{M}$ vs.\ $28.20\text{M}$), and training time by $4.6\times$ ($\sim 12\text{ min}$ vs.\ $\sim 55\text{ min}$ per fold), while outperforming UACC-GAN across dynamic, temporal-coherence, and OFDM communication metrics.
Single-step adversarial synthesis attains low inference latency ($1.23\text{ ms}$ batched / $2.58\text{ ms}$ at batch size $1$) and sharp static PDP ($0.096\text{ ms}$), yet compromises temporal dynamics. Specifically, UACC-GAN incurs $2.34\text{--}2.62\times$ higher Doppler error ($0.165\text{ Hz}$, with $2.5\times$ larger cross-fold variance) and $2.15\text{--}2.19\times$ worse complex ACF RMSE ($0.0331$ vs.\ $0.0151\text{--}0.0154$) than UWA-Flow.
These dynamic distortions manifest clearly as a pinched Doppler peak in Fig.~\ref{fig:physics_ofdm}(b), a spurious autocorrelation rebound near $\Delta t \approx 0.7\text{--}0.8\text{ s}$ in Fig.~\ref{fig:physics_ofdm}(c), and horizontal Doppler banding artifacts in the 2D scattering function in Fig.~\ref{fig:scattering_cdf}(d).
Consequently, UACC-GAN degrades OFDM BER fidelity ($0.293\text{ pp}$ MAE; $8.61\%$ vs.\ $8.94\%$ at $25\text{ dB}$) and collapses the $>10\%$ high-BER tail to $0.7\%$ ($7.4\times$ below UWA-Flow at $\text{NFE}=32$, Fig.~\ref{fig:scattering_cdf}(f)).

\textbf{Generalization and manifold diversity.} Multi-faceted nearest-neighbor and manifold diversity audits reveal no evidence of full-window or shift-invariant memorization. Across all $960$ pooled windows (Table~\ref{tab:ncs1_cv5_main} and Fig.~\ref{fig:scattering_cdf}(g)), UWA-Flow ($\text{NFE}=16$) exceeds the unseen real test-to-train separation across the entire lower tail of both phase-invariant $d_{\mathrm{NN}}$ ($\text{Min}=0.857$, $\text{P5}=0.885$, $\text{P10}=0.891$, $\text{P50}=0.911$ vs.\ real test $0.797 / 0.862 / 0.871 / 0.900$) and temporal-shift-invariant $d_{\mathrm{NN}}$ over shifts $\Delta t \in [-8,+8]$ snapshots ($\text{Min}=0.843$, $\text{P5}=0.869$, $\text{P50}=0.897$ vs.\ real test $0.781 / 0.836 / 0.883$).
We also compute $k$-NN ($k=5$) manifold metrics against unseen test sets in both a $10$-D physical descriptor space and a $128$-D reference VAE-latent summary space. UWA-Flow achieves the highest physical Precision ($0.999$), Recall ($0.518$ at $\text{NFE}=16$, $0.526$ at $\text{NFE}=32$), and Coverage ($0.720 / 0.740$) together with high latent Recall ($0.812$) and Coverage ($0.829 / 0.847$) among all learned baselines in Table~\ref{tab:ncs1_cv5_main}, decisively surpassing mode-collapsed UACC-GAN (physical Recall $0.299$, latent Coverage $0.064$).
Fig.~\ref{fig:cir_gallery} and the 2D scattering functions in Fig.~\ref{fig:scattering_cdf}(a)--(b) confirm this morphological realism across the $25$th, $50$th, and $75$th RMS delay-spread quartiles. UWA-Flow reproduces both the coherent direct-arrival ridges and the diffuse late-delay scattering texture of measured NCS1 channels ($\tau_{\mathrm{rms}} = 8.66, 8.81, 9.00\text{ ms}$ vs.\ ground truth $8.64, 8.83, 8.99\text{ ms}$) and overlays the measured delay-spread CDF tightly in Fig.~\ref{fig:scattering_cdf}(e).

\textbf{Comparison with classical statistical replay.} UWA-Flow outperforms classical statistical stochastic replay baselines across physical dynamics, communication-layer BER fidelity, and manifold diversity. As Table~\ref{tab:ncs1_cv5_main} shows, independent-tap WSSUS Tap-AR(8) breaks cross-delay correlation, inflating OFDM BER MAE to $2.389\text{ pp}$ ($13.2\times$ higher than UWA-Flow) and collapsing physical Recall to $0.058$. Low-rank SVD-AR(4) ($r=64$, $73.0\%$ energy) truncates the diffuse scattering tail, inflates PDP error to $3.642\text{ ms}$, and yields zero physical PRDC. Even when expanded to $r=256$ ($99.8\%$ energy, $0.466\text{ pp}$ BER MAE) or full-rank $r=510$ ($100\%$ energy, $9.3\text{ ms}$ single-core CPU), stationary linear-Gaussian SVD-AR(8) diverges from the measured communication-layer BER distribution. Relative to full-rank SVD-AR(8), UWA-Flow at $\text{NFE}=32$ cuts OFDM BER MAE by $2.53\times$ ($0.181$ vs.\ $0.459\text{ pp}$), matches measured $25\text{ dB}$ BER closely ($8.92\%$ vs.\ $8.94\%$, whereas SVD-AR(8) overshoots to $9.56\%$), cuts DS $W_1$ by $2.07\times$ ($0.080$ vs.\ $0.165\text{ ms}$), improves both Doppler ($0.063$ vs.\ $0.072\text{ Hz}$) and ACF ($0.0151$ vs.\ $0.0162$), and delivers far higher physical Recall and Coverage ($0.526 / 0.740$ vs.\ $0.300 / 0.593$). UWA-Flow thus surpasses stationary Gaussian statistical models on every physical and communication-layer fidelity metric.

\subsection{Controlled Architectural Ablations}
\label{sec:exp_ablation}

Comparing the last two rows of Table~\ref{tab:ncs1_cv5_main} at $\text{NFE}=16$ isolates the effect of offline-frozen single-sample VP-Decode.
Enabling VP-Decode reduces PDP $W_1$ by $38.3\%$ ($0.205 \to 0.126\text{ ms}$) and delay-spread $W_1$ by $22.9\%$ ($0.105 \to 0.081\text{ ms}$) while preserving ACF RMSE ($0.0154$) at negligible runtime cost. VP-Decode therefore serves as a lightweight calibrator for delay-domain energy fidelity and cross-fold stability.

To separate the contributions of the linear path and the ODE integrator order, we evaluated first-order Euler against second-order Heun across all $5$ folds under identical NFE budgets. At $\text{NFE}=16$, first-order Euler yields $0.119\text{ Hz}$ Doppler $W_1$, $0.281\text{ pp}$ BER MAE, and $1.4\%$ tail incidence. Under the exact same NFE budget, second-order Heun cuts Doppler $W_1$ by $40.9\%$ to $0.070\text{ Hz}$, lowers BER MAE by $33.6\%$ to $0.186\text{ pp}$, and lifts tail incidence by $3.2\times$ to $4.5\%$. At $\text{NFE}=32$, Heun likewise surpasses Euler on every metric ($0.063$ vs.\ $0.084\text{ Hz}$ Doppler, $0.181$ vs.\ $0.215\text{ pp}$ BER MAE, and $5.2\%$ vs.\ $3.2\%$ tail). This ablation establishes that UWA-Flow's low-NFE efficiency arises from the joint synergy of linear-path velocity parameterization and second-order Heun integration.

\begin{table*}[!t]
\centering
\caption{5-Fold Architectural Ablations on Watermark NCS1 (Mean $\pm$ Std)}
\label{tab:ncs1_ablation_cv5}
\renewcommand{\arraystretch}{1.13}
\setlength{\tabcolsep}{2.7pt}
\resizebox{\textwidth}{!}{%
\begin{tabular}{lccccccccccc}
\toprule
\textbf{Architectural Variant} & \textbf{Latent} & \textbf{VAE NMSE} & \textbf{E2E} & \textbf{PDP $W_1$} & \textbf{DS $W_1$} & \textbf{Dop $W_1$} & \textbf{ACF} & \textbf{BER MAE} & \textbf{CDF $W_1$} & \textbf{Gen.\ $>$10\%} & \textbf{Phys.\ PRDC} \\
 & (Elems.) & (dB) $\downarrow$ & (ms, N16) & (ms, N16/32) $\downarrow$ & (ms, N16) $\downarrow$ & (Hz, N16/32) $\downarrow$ & (N16/32) $\downarrow$ & (pp, N16/32) $\downarrow$ & (N16) $\downarrow$ & (N16/32, \%) & (P / R / C, N16) $\uparrow$ \\
\midrule
\textit{Real NCS1 Test (GT)} & -- & -- & -- & -- & -- & -- & -- & -- & -- & \textit{13.3} & -- \\
\midrule
$2\times$T, $z{=}2$ (Half-Cap.\ Sym.) & 16,384 & $-11.92\pm0.61$ & 20.2 & 0.207 / 0.195 & 0.112 & 0.220 / 0.220 & 0.0179 / 0.0181 & 0.865 / 0.877 & 0.0089 & 0.0 / 0.0 & -- \\
$1\times$T, $z{=}2$ (Unfolded, Dual-PE) & 32,768 & $-23.25\pm0.25$ & 38.1 & 0.141 / 0.136 & 0.091 & 0.100 / 0.085 & 0.0176 / 0.0172 & 0.219 / 0.197 & 0.0034 & 4.1 / 5.3 & 0.997 / 0.517 / \textbf{0.722} \\
$2\times$T, $z{=}4$ (w/o Delay Cond.) & 32,768 & \textbf{$-25.38\pm0.47$} & 20.5 & 0.211 / 0.205 & 0.154 & \textbf{0.061 / 0.060} & \textbf{0.0151 / 0.0150} & \textbf{0.171} / 0.174 & \textbf{0.0032} & \textbf{7.2 / 8.1} & 0.978 / \textbf{0.547} / 0.707 \\
$2\times$T, $z{=}4$ (Static Dual-PE) & 32,768 & \textbf{$-25.38\pm0.47$} & 20.2 & \textbf{0.109 / 0.110} & 0.087 & 0.076 / 0.061 & 0.0157 / \textbf{0.0147} & 0.193 / \textbf{0.167} & 0.0035 & 3.5 / 4.5 & \textbf{0.999} / 0.453 / 0.705 \\
$2\times$T, $z{=}4$ (Static FiLM, $w{=}1$) & 32,768 & \textbf{$-25.38\pm0.47$} & 20.0 & 0.112 / 0.114 & \textbf{0.075} & 0.078 / 0.065 & 0.0161 / 0.0154 & 0.209 / 0.184 & 0.0035 & 4.1 / 5.1 & 0.995 / 0.493 / 0.686 \\
\textbf{UWA-Flow ($2\times$T, $z{=}4$ + Annealed FiLM)} & \textbf{32,768} & \textbf{$-25.38\pm0.47$} & \textbf{19.9} & 0.126 / 0.122 & 0.081 & 0.070 / 0.063 & 0.0154 / 0.0151 & 0.186 / 0.181 & 0.0034 & 4.5 / 5.2 & \textbf{0.999} / 0.518 / 0.720 \\
\bottomrule
\end{tabular}}
\end{table*}

Table~\ref{tab:ncs1_ablation_cv5} dissects latent capacity, temporal channel folding, and delay conditioning across all $5$ folds and establishes two architectural conclusions.
\textbf{Capacity and temporal channel folding.} Channel folding ($2\times$T, $z{=}4$, $32{,}768$ elements) removes the low-capacity bottleneck and improves both fidelity and speed under matched conditioning. Expanding total latent dimensionality from $16{,}384$ ($2\times$T, $z{=}2$) to $32{,}768$ elements lifts reconstruction NMSE by $+13.46\text{ dB}$ and removes BER collapse ($0.865 \to 0.186\text{ pp}$). Isolating temporal folding under the identical Static Dual-PE conditioning (Row 2 vs.\ Row 4) at matched $32{,}768$-element capacity cuts U-Net feature area by $2\times$ (reducing $\text{NFE}=16$ latency from $38.1$ to $20.2\text{ ms/ch}$), doubles the temporal receptive field, and improves reconstruction NMSE ($-25.38$ vs.\ $-23.25\text{ dB}$), PDP ($0.110$ vs.\ $0.136\text{ ms}$ at $\text{NFE}=32$), DS ($0.087$ vs.\ $0.091\text{ ms}$), Doppler ($0.061$ vs.\ $0.085\text{ Hz}$), ACF ($0.0147$ vs.\ $0.0172$), and BER MAE ($0.167$ vs.\ $0.197\text{ pp}$).
\textbf{Delay conditioning and flow-time annealing.} Delay conditioning introduces a clear Pareto trade-off across static multipath fidelity, dynamic fading, and manifold recall, where Annealed Delay-FiLM achieves a balanced trade-off across delay-domain fidelity, temporal dynamics, and distributional coverage. Removing delay conditioning ($2\times$T, $z{=}4$ w/o Delay Cond.) yields the strongest dynamic and tail statistics ($0.061 / 0.060\text{ Hz}$ Doppler, $0.0151 / 0.0150$ ACF, $0.171\text{ pp}$ BER MAE and $0.0032$ CDF $W_1$ at $\text{NFE}=16$, $7.2\% / 8.1\%$ tail, and $0.547$ Recall), yet introduces pronounced multipath drift across all $5/5$ folds (PDP $0.211 / 0.205\text{ ms}$, DS $0.154\text{ ms}$, Fold-2 BER MAE $0.438\text{ pp}$, and $0.978$ Precision). Under our ISI-free long-CP OFDM benchmark ($T_{\mathrm{CP}}=32\text{ ms}$), mean BER responds strongly to intra-symbol Doppler and mildly to sub-millisecond PDP shifts, whereas general-purpose UWA simulation for short-CP links, timing synchronization, or sparse delay-domain equalization requires suppressing this cross-fold multipath drift. Conversely, Static Dual-PE attains the lowest static PDP ($0.109 / 0.110\text{ ms}$) and the lowest $\text{NFE}=32$ BER MAE ($0.167\text{ pp}$) and ACF ($0.0147$), yet compresses manifold Recall to $0.453$ and $\text{NFE}=16$ tail incidence to $3.5\%$ while trailing Annealed Delay-FiLM at $\text{NFE}=16$ on $8$ of $9$ evaluated metrics (DS, Doppler, ACF, BER MAE, CDF $W_1$, $>10\%$ tail, Recall, and Coverage, with equal $0.999$ Precision). Relative to w/o Delay Cond., Annealed Delay-FiLM cuts PDP error by $40.3\%$ ($0.205 \to 0.122\text{ ms}$) and DS error by $47.4\%$ ($0.151 \to 0.080\text{ ms}$) while attaining $0.999$ Precision and the highest Coverage among channel-folded variants ($0.720$, matching unfolded $0.722$); relative to Static Dual-PE at $\text{NFE}=16$, it lifts Recall by $+0.065$ ($0.453 \to 0.518$) and tail coverage by $+28.6\%$ ($3.5\% \to 4.5\%$). Isolating the flow-time schedule against Static Delay-FiLM ($w(s)=1$, Row 5 vs.\ Row 6, identical $2.005\text{M}$ FiLM backbone and injection layers) confirms the independent contribution of annealing: while constant $w(s)=1$ achieves slightly tighter static delay ($0.112\text{ ms}$ PDP, $0.075\text{ ms}$ DS), annealing by $(1-s)^2$ improves every dynamic, BER, tail, and manifold metric at both $\text{NFE}=16$ and $\text{NFE}=32$, reducing $\text{NFE}=16$ Doppler error by $10.3\%$ ($0.078 \to 0.070\text{ Hz}$), ACF ($0.0161 \to 0.0154$), and BER MAE by $11.0\%$ ($0.209 \to 0.186\text{ pp}$), while lifting tail incidence ($4.1\% \to 4.5\%$), Precision ($0.995 \to 0.999$), Recall ($0.493 \to 0.518$), and Coverage ($0.686 \to 0.720$).

\subsection{Second Independent Scenario: Native 5-Fold CV on Watermark NOF1}
\label{sec:exp_nof1}

To assess transferability across distinct acoustic environments and fading regimes, we perform independent $5$-fold record-level cross-validation on Watermark NOF1 (Oslofjord shallow water, $10\text{ m}$ depth, slow-fading multipath, all $60$ recordings NOF1\_001.mat--NOF1\_060.mat)~\cite{vanwalree2017watermark}, using $48$ training and $12$ unseen test records per fold ($480$ non-overlapping unseen windows total).
To avoid artificial temporal resampling, we operate at NOF1's native snapshot rate $f_{s,t} = 7.8125\text{ Hz}$ ($T=32$ snapshots $= 4.096\text{ s}$) across the first $D=512$ delay taps ($32.0\text{ ms}$, capturing $95.9\%$ of total channel energy, peak-aligned to $l_{\mathrm{pk}}=64$). We apply the identical $512$-tap sparse-plus-ridge OFDM replay receiver ($S_p=2$, $\lambda=0.15$) and \textbf{retrain the exact $2.43\text{M}$ UWA-Flow architecture from scratch per fold using fixed NCS1 hyperparameters without retuning}.
We compute physical-feature PRDC ($k=5$)~\cite{kynkaanniemi2019pr,naeem2020prdc} after fold-wise standardization by measured test windows. Because NOF1's Nyquist frequency is $3.90625\text{ Hz}$ (making the NCS1 $|\nu|>5\text{ Hz}$ energy descriptor identically zero), nine observable physical descriptors enter the metric (mean delay, RMS delay spread, late-energy fraction, normalized PDP peak, RMS Doppler spread, and normalized complex ACF magnitudes at lags $1,2,4,8$).

\begin{table*}[!t]
\centering
\caption{5-Fold Cross-Validation Comparison on Watermark NOF1 (Mean $\pm$ Std)}
\label{tab:nof1_cv5}
\renewcommand{\arraystretch}{1.13}
\setlength{\tabcolsep}{3.8pt}
\resizebox{\textwidth}{!}{%
\begin{tabular}{lcccccccc}
\toprule
\textbf{Method (NOF1 5-Fold Mean $\pm$ Std)} & \textbf{PDP $W_1$} & \textbf{DS $W_1$} & \textbf{Doppler $W_1$} & \textbf{ACF} & \textbf{BER MAE} & \textbf{CDF $W_1$} & \textbf{25 dB BER} & \textbf{9-D Phys.\ PRDC} \\
 & (ms) $\downarrow$ & (ms) $\downarrow$ & (Hz) $\downarrow$ & RMSE $\downarrow$ & (pp) $\downarrow$ & $\downarrow$ & (\%) & (P / R / C) $\uparrow$ \\
\midrule
\textbf{Real NOF1 Test (GT)} & -- & -- & -- & -- & -- & -- & \textbf{0.80$\pm$0.06} & -- \\
\textit{Real Train$\to$Test (Emp.\ Ref.)} & \textit{0.115$\pm$0.049} & \textit{0.159$\pm$0.039} & \textit{0.0111$\pm$0.0041} & \textit{0.0105} & \textit{0.451$\pm$0.324} & \textit{0.0058} & \textit{0.81} & \textit{0.477 / 0.919 / 0.367} \\
\midrule
SVD-AR(4) ($r{=}64$)~\cite{liu2026svdar} & 0.436$\pm$0.039 & 1.389$\pm$0.093 & 0.0349$\pm$0.0101 & 0.0875 & 0.565$\pm$0.472 & 0.0075 & 0.81 & 0.000 / 0.000 / 0.000 \\
SVD-VAR(4) ($r{=}64$) & 0.447$\pm$0.073 & 1.374$\pm$0.097 & 0.0340$\pm$0.0110 & 0.1128 & \textbf{0.537$\pm$0.530} & \textbf{0.0071} & 0.75 & 0.000 / 0.000 / 0.000 \\
\midrule
\textbf{UWA-Flow ($\text{NFE}=16$)} & \textbf{0.124$\pm$0.037} & \textbf{0.143$\pm$0.037} & 0.0162$\pm$0.0078 & 0.0209 & 0.571$\pm$0.473 & 0.0076 & 0.78 & 0.512 / \textbf{0.942} / 0.417 \\
\textbf{UWA-Flow ($\text{NFE}=32$)} & 0.125$\pm$0.051 & 0.146$\pm$0.032 & \textbf{0.0133$\pm$0.0070} & \textbf{0.0179} & 0.548$\pm$0.486 & 0.0076 & \textbf{0.80} & \textbf{0.562} / 0.921 / \textbf{0.429} \\
\bottomrule
\end{tabular}}
\end{table*}

Table~\ref{tab:nof1_cv5} and the NOF1 VAE ablation confirm consistent cross-scenario generalization.
On slow-fading shallow water, UWA-Flow converges reliably via independent per-fold retraining with fixed hyperparameters. At $\text{NFE}=16/32$, PDP ($0.124 / 0.125\text{ ms}$), delay spread ($0.143 / 0.146\text{ ms}$), Doppler ($0.0162 / 0.0133\text{ Hz}$), ACF RMSE ($0.0209 / 0.0179$), and $25\text{ dB}$ BER ($0.78\%$ at $\text{NFE}=16$, matching ground truth at $0.80\%$ at $\text{NFE}=32$) align closely with Real Train$\to$Test. While low-rank SVD-VAR(4) yields a slightly lower BER MAE ($0.537$ vs.\ $0.548\text{ pp}$), both low-rank SVD-AR/VAR baselines collapse to zero physical PRDC and incur $9.6\times$ larger delay-spread error and $4.9\times$ larger ACF error. By contrast, UWA-Flow attains strong 9-D physical PRDC ($\text{NFE}=16$: $0.512, 0.942, 0.298, 0.417$; $\text{NFE}=32$: $0.562, 0.921, 0.345, 0.429$, exceeding the Real Train$\to$Test reference on Precision, Recall, and Coverage).
The NOF1 5-fold VAE ablation likewise confirms the cross-regime gain of channel folding. The $2\times$T, $z{=}4$ VAE achieves $-27.51 \pm 0.52\text{ dB}$ reconstruction NMSE ($0.0009\text{ Hz}$ Doppler), outperforming unfolded $1\times$T, $z{=}2$ ($-21.70 \pm 0.75\text{ dB}$) by $5.81\text{ dB}$ and half-capacity $2\times$T, $z{=}2$ ($-13.81 \pm 0.24\text{ dB}$) by $13.70\text{ dB}$. These consistent cross-regime gains confirm that UWA-Flow generalizes cleanly across both fast-fading continental-shelf and slow-fading shallow-water channels.

\subsection{Downstream Utility: 2D Neural OFDM Channel Estimation}
\label{sec:exp_downstream}

\begin{figure*}[!t]
\centering
\includegraphics[width=0.84\textwidth]{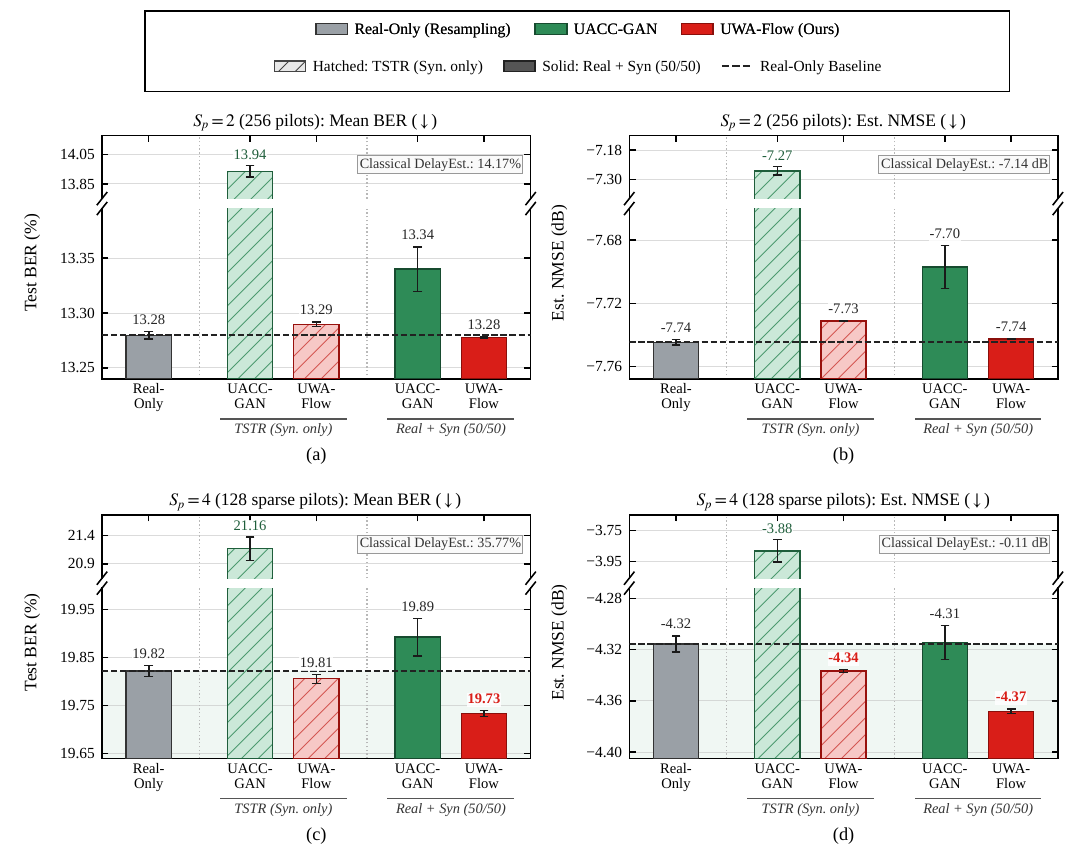}
\caption{Downstream 2D neural OFDM channel estimation on unseen NCS1 recordings under $S_p=2$ (top) and $S_p=4$ (bottom).}
\label{fig:neural_rx}
\end{figure*}

We evaluate the practical utility of synthesized channels on the 2D time-frequency neural OFDM channel estimator (ChannelEstimator2D, Section~\ref{sec:neural_rx}) across $3$ independent generator/training seeds ($42, 123, 2026$).
All generative models (UWA-Flow at $\text{NFE}=16$ and UACC-GAN at $\text{NFE}=1$) and the Real-Only (Resampling) baseline access strictly the exact same $40$ training recordings ($1{,}240$ windows). Each generator synthesizes $2{,}480$ fresh channels ($2\times$ the real window count), and we evaluate all trained estimators on the $10$ unseen real validation recordings ($160$ windows) via full continuous time-domain convolution and MMSE equalization.
Table~\ref{tab:ncs1_downstream_rx} and Fig.~\ref{fig:neural_rx} summarize the results under both alias-free ($S_p=2$) and half-pilot-density ($S_p=4$, $1.5\times$ data subcarriers) configurations.

\begin{table*}[!t]
\centering
\caption{Downstream 2D Neural OFDM Channel Estimation on Unseen NCS1 Records (Mean $\pm$ Std)}
\label{tab:ncs1_downstream_rx}
\renewcommand{\arraystretch}{1.14}
\setlength{\tabcolsep}{4.8pt}
\begin{tabular}{lccccc}
\toprule
\textbf{Training Regime} & \textbf{$S_p{=}2$ BER (\%)} $\downarrow$ & \textbf{$S_p{=}2$ NMSE (dB)} $\downarrow$ & \textbf{$S_p{=}4$ BER (\%)} $\downarrow$ & \textbf{$S_p{=}4$ 25dB (\%)} $\downarrow$ & \textbf{$S_p{=}4$ NMSE (dB)} $\downarrow$ \\
\midrule
\textit{Oracle Ideal-CSI MMSE} & \textit{9.913} & -- & \textit{9.906} & \textit{6.230} & -- \\
Classical DelayEstimator & 14.173 & $-7.141$ & 35.772 & 34.200 & $-0.115$ \\
Real-Only (Resampling, 40 rec.) & 13.280$\pm$0.004 & $-7.745\pm0.002$ & 19.823$\pm$0.011 & 16.611$\pm$0.009 & $-4.316\pm0.006$ \\
\midrule
TSTR: UACC-GAN & 13.936$\pm$0.039 & $-7.265\pm0.017$ & 21.164$\pm$0.205 & 18.065$\pm$0.220 & $-3.882\pm0.073$ \\
\textbf{TSTR: UWA-Flow (Ours)} & \textbf{13.290$\pm$0.002} & \textbf{$-7.731\pm0.000$} & \textbf{19.806$\pm$0.009} & \textbf{16.582$\pm$0.009} & \textbf{$-4.337\pm0.001$} \\
\midrule
Aug: Real + UACC-GAN & 13.340$\pm$0.020 & $-7.697\pm0.014$ & 19.893$\pm$0.039 & 16.665$\pm$0.042 & $-4.315\pm0.013$ \\
\textbf{Aug: Real + UWA-Flow (Ours)} & \textbf{13.278$\pm$0.001} & \textbf{$-7.743\pm0.000$} & \textbf{19.734$\pm$0.006} & \textbf{16.502$\pm$0.005} & \textbf{$-4.368\pm0.002$} \\
\bottomrule
\end{tabular}
\end{table*}

In the sparse-pilot de-aliasing regime ($S_p=4$), UWA-Flow delivers consistent unseen-record gains over real-only resampling (Table~\ref{tab:ncs1_downstream_rx} and Fig.~\ref{fig:neural_rx}). When comb pilots are thinned to $S_p=4$ ($128$ pilots, halving pilot overhead and increasing data-carrying subcarriers by $1.5\times$ from $256$ to $384$), classical symbol-by-symbol DelayEstimator collapses to $35.77\%$ BER ($-0.115\text{ dB}$ NMSE) due to the Nyquist delay-period violation \eqref{eq:nyquist_delay}. By exploiting 2D time-frequency channel structure, ChannelEstimator2D trained on Real-Only (Resampling) reduces BER to $19.823 \pm 0.011\%$ ($-4.316\text{ dB}$ NMSE). Pure-synthetic TSTR: UWA-Flow ($19.806 \pm 0.009\%$, $-4.337\text{ dB}$) surpasses real-only resampling on $8/10$ independent unseen recordings using zero measured training channels. Combining real and synthetic channels (Real + UWA-Flow) further lowers unseen-record BER to $\mathbf{19.734 \pm 0.006\%}$ ($-0.089\text{ pp}$ overall, $-0.109\text{ pp}$ at $25\text{ dB}$, $-0.052\text{ dB}$ NMSE), improving all $10/10$ unseen recordings ($95\%$ paired bootstrap CI $[-0.102,-0.072]\text{ pp}$, paired $t$-test $p = 2.0\times 10^{-6}$, Wilcoxon signed-rank $p = 0.0020$). Under dense alias-free pilots ($S_p=2$), TSTR: UWA-Flow attains near-lossless transfer ($13.290\%$ vs.\ $13.280\%$), and Real + UWA-Flow edges below Real-Only ($13.278\%$, improving $7/10$ unseen records).

Across both pilot densities, UWA-Flow substantially outperforms UACC-GAN on downstream receiver generalization. Despite achieving sharp static PDP ($0.096\text{ ms}$, Table~\ref{tab:ncs1_cv5_main}), TSTR: UACC-GAN degrades BER by $+0.65\text{ pp}$ on $S_p=2$ ($13.936\%$, $-7.265\text{ dB}$) and $+1.34\text{ pp}$ on $S_p=4$ ($21.164 \pm 0.205\%$, $-3.882\text{ dB}$). Mixing UACC-GAN into real training data degrades performance on all $10/10$ unseen recordings in both regimes ($+0.060\text{ pp}$ on $S_p=2$; $+0.070\text{ pp}$ on $S_p=4$, Wilcoxon $p=0.0020$). Downstream neural receiver generalization therefore depends directly on full 2D delay-Doppler coherence and manifold diversity, where UWA-Flow excels.

\begin{figure*}[!t]
\centering
\includegraphics[width=0.84\textwidth]{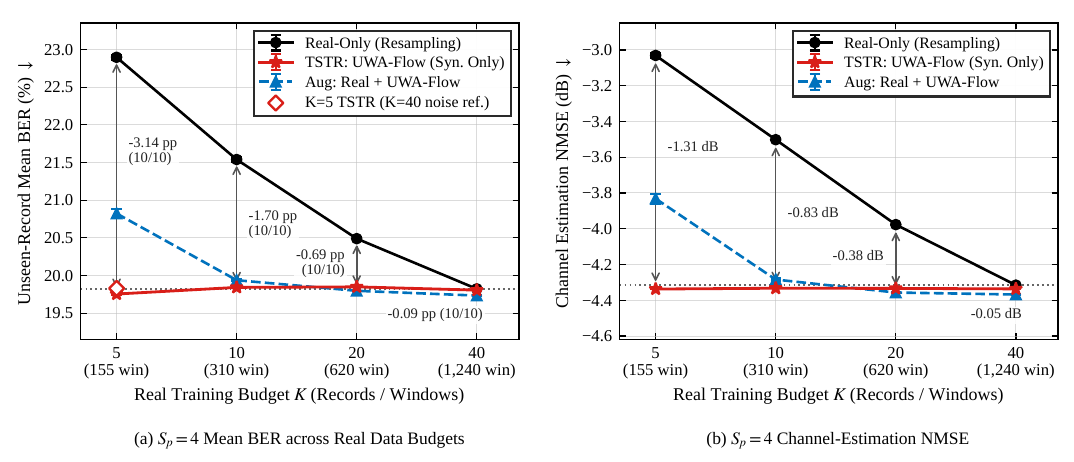}
\caption{Low-data downstream neural OFDM estimation across real training budgets $K \in \{5,10,20,40\}$ ($S_p=4$): (a)~unseen-record mean BER and (b)~NMSE.}
\label{fig:lowdata_curve}
\end{figure*}

To examine practical utility under scarce sea-trial measurements, we construct a leak-free low-data learning curve across nested deterministic prefixes of the first $K \in \{5, 10, 20, 40\}$ training records at $S_p=4$ (Table~\ref{tab:lowdata_curve} and Fig.~\ref{fig:lowdata_curve}). For every budget $K$, we train the channel-folded VAE, latent normalization statistics, AnnealedDelayUNet velocity network, offline VP-Decode calibration, and OFDM reference power \textbf{from scratch using only those $K$ training records}, without accessing the remaining $40-K$ training records or the $10$ unseen validation records; Real-Only, TSTR, and hybrid augmentation share identical $3{,}000$-step optimization and fresh AWGN randomization budgets across all $3$ training seeds.

\begin{table*}[!t]
\centering
\caption{Low-Data Downstream Neural OFDM Estimation across Training Budgets $K$ ($S_p{=}4$)}
\label{tab:lowdata_curve}
\renewcommand{\arraystretch}{1.13}
\setlength{\tabcolsep}{4.0pt}
\resizebox{\textwidth}{!}{%
\begin{tabular}{lccccccc}
\toprule
\textbf{Real Budget $K$ (Windows)} & \textbf{Real-Only} & \textbf{TSTR: UWA-Flow} & \textbf{Aug: Real + UWA-Flow} & \textbf{Best Net Gain} & \textbf{NMSE Gain} & \textbf{Improved} & \textbf{Wilcoxon} \\
 & BER (\%) $\downarrow$ & BER (\%) $\downarrow$ & BER (\%) $\downarrow$ & (Mean / 25 dB BER) & (dB) & (of 10 rec.) & $p$-value \\
\midrule
$K = 5$ (155 win) & 22.90$\pm$0.04 & \textbf{19.75$\pm$0.01} & 20.82$\pm$0.06 & \textbf{$-3.14$ / $-4.23$ pp} (TSTR) & \textbf{$-1.31$} & \textbf{10 / 10} & 0.0020 \\
$K = 10$ (310 win) & 21.54$\pm$0.04 & \textbf{19.84$\pm$0.00} & 19.94$\pm$0.01 & \textbf{$-1.70$ / $-2.27$ pp} (TSTR) & \textbf{$-0.83$} & \textbf{10 / 10} & 0.0020 \\
$K = 20$ (620 win) & 20.49$\pm$0.02 & 19.85$\pm$0.00 & \textbf{19.80$\pm$0.00} & \textbf{$-0.69$ / $-0.90$ pp} (Aug) & \textbf{$-0.38$} & \textbf{10 / 10} & 0.0020 \\
$K = 40$ (1,240 win) & 19.82$\pm$0.01 & 19.81$\pm$0.01 & \textbf{19.73$\pm$0.01} & \textbf{$-0.09$ / $-0.11$ pp} (Aug) & \textbf{$-0.05$} & \textbf{10 / 10} & 0.0020 \\
\bottomrule
\end{tabular}}
\end{table*}

Table~\ref{tab:lowdata_curve} and Fig.~\ref{fig:lowdata_curve} show that UWA-Flow delivers substantial unseen-record gains whenever real sea-trial data are scarce. At $K=5$, pure-synthetic training (TSTR) cuts unseen-record mean BER by $-3.14\text{ pp}$ ($-4.23\text{ pp}$ at $25\text{ dB}$; $-1.31\text{ dB}$ NMSE). At $K=10$ and $K=20$, UWA-Flow lowers mean BER by $-1.70\text{ pp}$ ($-0.83\text{ dB}$ NMSE) and $-0.69\text{ pp}$ ($-0.38\text{ dB}$ NMSE). Every budget from $K=5$ to $K=40$ improves all $10/10$ unseen recordings (Wilcoxon $p=0.0020$). The optimal training strategy follows a clean budget rule: pure-synthetic TSTR excels at scarce budgets ($K=5,10$) by supplying diverse channel realizations without repeatedly recycling $155\text{--}310$ real windows, whereas $50/50$ hybrid augmentation (Real + UWA-Flow) leads at larger budgets ($K=20,40$).
To compare $K=5$ TSTR directly against $K=40$ Real-Only on an identical noise scale, we re-evaluated both under the exact $K=40$ reference received power, matched validation records, OFDM frame, and noise seeds. Across six SNRs ($0\text{--}25\text{ dB}$), $K=5$ TSTR achieves observed mean BER within $+0.0062\text{ pp}$ of $K=40$ Real-Only ($19.8287\%$ vs.\ $19.8225\%$, $95\%$ CI $[-0.0260,+0.0460]\text{ pp}$ falling inside a $\pm 0.05\text{ pp}$ margin, $7/10$ records lower, Wilcoxon $p=0.5566$), lowers $25\text{ dB}$ BER ($16.5959\%$ vs.\ $16.6112\%$), and surpasses $K=40$ Real-Only on channel-estimation NMSE ($-4.3304$ vs.\ $-4.3156\text{ dB}$, $9/10$ records improved, Wilcoxon $p=0.0488$). Under this fixed nested-prefix protocol and matched evaluation noise, UWA-Flow trained on one-eighth of the real records approaches full-budget real-only BER while improving NMSE on unseen sea-trial channels.

\section{Physical-Layer Mechanism Analysis and Design Guidelines}
\label{sec:discussion}

\subsection{Physical-Layer and Architectural Drivers of High-BER Fading Tails}
\label{sec:limitation_tail}

Across all $5$ folds, UWA-Flow closely matches average-performance fidelity (mean BER MAE $0.181\text{ pp}$ vs.\ $0.192\text{ pp}$ real reference; $90$th-percentile BER $9.76\%$ vs.\ $10.11\%$), whereas severe-fading incidence ($>10\%$ BER) stands at $4.5\%\text{--}5.2\%$ for $\text{NFE}=16\text{--}32$ and $6.5\%$ for $\text{NFE}=128$ against $13.3\%$ measured and $6.6\%$ for CIR-CFM at $\text{NFE}=256$ (Table~\ref{tab:ncs1_cv5_main}). This distinction defines the operational boundary cleanly. UWA-Flow directly supports average link replay and neural receiver training, while extreme outage-probability certification requires explicit tail calibration.
We test two physical hypotheses. Hypothesis~1 (gain--shape coupling) attributes high-error events to low-RMS-gain windows co-occurring with harsher normalized shapes. Hypothesis~2 (intra-symbol ICI) attributes them to rapid intra-symbol time variation that induces off-diagonal ICI across pilots and data subcarriers even at identical RMS gain.

To test Hypothesis~1 directly on the proposed UWA-Flow architecture (channel-folded $2\times$T, $z{=}4$ VAE and AnnealedDelayUNet) over the fixed NCS1 split ($40$ training, $10$ validation, $10$ holdout), we define low-gain windows as those below the training first quartile ($12/36$ validation and $18/32$ holdout low-gain windows exceed $10\%$ BER at $25\text{ dB}$). Across four seeds ($42, 123, 2026, 2027$) at $\text{NFE}=16$, conditioning the velocity U-Net on standardized log-RMS gain lowers low-gain exceedance error from $32.72$ to $24.09\text{ pp}$ on validation ($-8.63\text{ pp}$) and from $55.64$ to $47.00\text{ pp}$ on holdout ($-8.64\text{ pp}$), while increasing non-low-gain holdout exceedance error slightly ($6.09 \to 6.50\text{ pp}$). Because substantial low-gain exceedance error ($24.09\text{ pp}$ validation, $47.00\text{ pp}$ holdout) persists even under gain conditioning, gain--shape coupling accounts for a partial share of the tail while leaving the dominant mechanism to equal-gain dynamics.

To test Hypothesis~2 at matched gain on the exact same four-seed UWA-Flow batches, we paired each measured high-BER, low-gain window with one generated low-gain window by minimizing absolute RMS gain difference in dB across six validation and eight holdout records. Using identical frozen generation batches, OFDM frames, and noise realizations, we intervened inside the replay receiver by subtracting exact off-diagonal ICI from pilot observations, data observations, or both prior to channel estimation and equalization.

\begin{figure}[t]
\centering
\includegraphics[width=0.78\columnwidth]{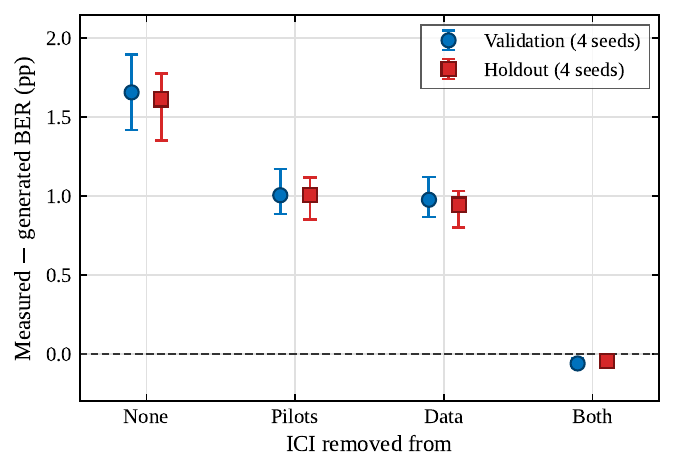}
\caption{Controlled ICI-removal BER gap between measured high-error windows and gain-matched UWA-Flow windows at $25\text{ dB}$.}
\label{fig:tail_ici}
\end{figure}

As Fig.~\ref{fig:tail_ici} shows, removing pilot ICI alone leaves $1.004\text{ pp}$ (validation) and $1.004\text{ pp}$ (holdout), and removing data ICI alone leaves $0.976$ and $0.945\text{ pp}$. Joint removal of pilot and data ICI closes the signed BER gap from $+1.655$ to $-0.060\text{ pp}$ on validation ($6/6$ records improved) and from $+1.611$ to $-0.045\text{ pp}$ on holdout ($8/8$ records improved).
To eliminate any asymmetric BER-selection bias in this paired comparison, we also run a symmetric full-distribution audit applying identical $2\times 2$ ICI removal to all $160$ measured windows and all $4\times 160$ generated windows on both splits, together with the realized normalized off-diagonal ICI power ratio $\eta_{\mathrm{ICI}} = \sum_{s,k}|Y_{\mathrm{clean}}[s,k] - H_{\mathrm{diag}}[s,k]X[s,k]|^2 / \sum_{s,k}|Y_{\mathrm{clean}}[s,k]|^2$. UWA-Flow reproduces the ensemble mean $\eta_{\mathrm{ICI}}$ closely ($9.93\%$ generated vs.\ $9.98\%$ validation and $10.33\%$ holdout), yet compresses its upper tail ($90$th percentile $11.03\%$ vs.\ $11.76\% / 12.20\%$; low-gain mean $9.88\%$ vs.\ $11.42\% / 11.94\%$). Under symmetric full-distribution replay, removing pilot or data ICI alone drops $>10\%$ exceedance to $0.00\%$ in both measured and generated ensembles while leaving a $0.22\text{--}0.34\text{ pp}$ P90 BER gap; removing both pilot and data ICI symmetrically eliminates the overall ($6.72 / 16.09\text{ pp} \to 0.00\text{ pp}$) and low-gain ($32.72 / 55.64\text{ pp} \to 0.00\text{ pp}$) tail exceedance gaps and reduces P90 BER from $9.92\%$ vs.\ $9.57\%$ (validation) and $10.24\%$ vs.\ $9.56\%$ (holdout) to $0.99\%$ vs.\ $1.10\%$ and $1.03\%$ vs.\ $1.10\%$. Within this gain-matched and full-distribution OFDM replay protocol, joint pilot-and-data intra-symbol ICI accounts for the measured high-BER tail gap.

To quantify upstream generative contributions across all $5$ folds ($960$ unseen windows), we run a zero-retrain attribution ladder. Pairing measured test shapes with independent training gains keeps $>10\%$ tail incidence virtually unchanged ($13.3\% \to 13.0\%$). Replaying frozen channel-folded $2\times$T, $z{=}4$ VAE reconstructions preserves $10.8\%$ tail incidence (Doppler $W_1=0.005\text{ Hz}$, ACF RMSE $=0.0003$), while unfolded $1\times$T, $z{=}2$ reconstructions retain $14.2\%$ ($14.0\%$ with independent gains, Doppler $W_1=0.001\text{ Hz}$). Sweeping ODE resolution of UWA-Flow from $\text{NFE}=128$ ($6.5\%$, matching direct-domain CIR-CFM at $\text{NFE}=256$, $6.6\%$) down to $\text{NFE}=64 / 32 / 16$ gives $5.4\% / 5.2\% / 4.5\%$, which isolates a $2.0\text{ pp}$ ODE discretization share. Table~\ref{tab:ncs1_ablation_cv5} further shows how delay conditioning modulates the upper tail. Replacing static Dual-PE ($3.5\% / 4.5\%$) with flow-time-annealed Delay-FiLM raises tail incidence to $4.5\% / 5.2\%$ while cutting PDP error by $40.3\%$ over unconditioned generation ($7.2\% / 8.1\%$). Across the remaining $4.3\text{ pp}$ gap between frozen VAE reconstructions ($10.8\%$) and $\text{NFE}=128$ generation ($6.5\%$), both latent UWA-Flow and direct-domain CIR-CFM ($6.6\%$) saturate at the same level under the same $48$-record training budget and Gaussian-prior MSE objective. Separating finite-sample rare-event scarcity from prior-objective smoothing requires controlled heavy-tailed prior or importance-weighted loss experiments.

\subsection{Architectural Selection and Design Guidelines}
\label{sec:guidelines}

Within doubly-dispersive sea-trial regimes comparable to Watermark NCS1 and NOF1, our dual-scene benchmarks and controlled $5$-fold ablations distill four practical design guidelines.

\textbf{Latent capacity and channel folding.} Preserve sufficient latent information capacity ($32{,}768$ elements here) through temporal channel folding ($2\times$T, $z{=}4$) with multi-domain physics loss \eqref{eq:vae_loss}. Folding time into channels avoids low-capacity collapse ($-11.92 \to -25.38\text{ dB}$ NMSE), doubles the velocity U-Net's temporal receptive field, and cuts synthesis latency by $1.9\times$ compared with unfolded $1\times$-time latents.

\textbf{Flow-time-annealed delay conditioning.} Pair deep-block flow-time-annealed Delay-FiLM \eqref{eq:annealed_film} with second-order Heun integration at $\text{NFE}=16\text{--}32$ ($8\text{--}16$ Heun steps) as a balanced default. Annealing delay conditioning by $(1-s)^2$ curbs cross-fold multipath drift ($-40.3\%$ PDP error and $-47.4\%$ DS error over unconditioned flows) while retaining higher physical Recall ($0.518$ vs.\ $0.453$) and stronger $\text{NFE}=16$ dynamics than static Dual-PE. Specialized workflows can tune this trade-off directly by selecting static Dual-PE when minimizing static PDP ($0.109\text{ ms}$) or $\text{NFE}=32$ mean BER ($0.167\text{ pp}$) outweighs manifold Recall, or disabling delay conditioning when maximizing dynamic Doppler/tail coverage ($7.2\%\text{--}8.1\%$) outweighs cross-fold PDP tightness.

\textbf{Alias-free replay and empirical anchoring.} Enforce the periodic-aliasing-free comb-pilot criterion \eqref{eq:nyquist_delay} ($S_p=2$ for $510$ taps) in wideband OFDM replay and benchmark all generative metrics against an empirical Real Train$\to$Test reference.

\textbf{Task-matched generator selection.} Match the generator paradigm to operational requirements. Deploy UWA-Flow ($\text{NFE}=16/32$) for fast average-performance wideband OFDM replay, physical manifold coverage, and low-data sparse-pilot neural receiver training ($K \le 20$), reserving tail-calibrated simulators for extreme outage certification. Reserve full-rank stationary SVD-AR(8) for CPU-only second-order approximations where $2.53\times$ higher BER error is acceptable. Reserve direct-domain CIR-CFM ($\text{NFE}=64/256$) for offline workflows tolerating $19.3\text{--}20.9\times$ higher converged latency and late-delay floor elevation. Avoid adapted WGAN-GP whenever temporal coherence or neural receiver generalization is required.

\section{Conclusion}
\label{sec:conclusion}

We presented UWA-Flow, a lightweight, delay-Doppler-aware latent linear-path conditional flow matching framework for native-resolution doubly-dispersive underwater acoustic TVIR synthesis.
Integrating a physics-aware channel-folded $2\times$-time, $2\times$-delay, $4$-channel 2D KL-VAE, a flow-time-annealed Delay-FiLM velocity U-Net with second-order Heun integration, and offline-frozen single-sample VP-Decode, UWA-Flow delivers batch-size-$1$ streaming synthesis with zero test leakage across $120$ sea-trial recordings spanning fast-fading continental-shelf (Watermark NCS1) and slow-fading shallow-water (Watermark NOF1) environments.
Under leak-free $5$-fold cross-validation with a comb-pilot delay-aliasing-free continuous time-varying OFDM replay receiver, UWA-Flow converges at $\text{NFE}=16\text{--}32$ ($1.31\times$ faster than direct-domain flow matching at matched $\text{NFE}=16$ and $19.3\text{--}20.9\times$ faster than its converged $\text{NFE}=256$ point), cuts parameter count by $12.7\text{--}13.6\times$ over adapted WGAN-GP while outperforming it by $2.15\text{--}2.62\times$ in Doppler and temporal coherence, lowers OFDM BER error by $2.53\times$ relative to full-rank classical SVD-AR(8) while surpassing it on Doppler and ACF, and generalizes to NOF1 via independent retraining with fixed hyperparameters.
Controlled ablations together with paired and symmetric full-distribution ICI audits clarify how channel folding, flow-time-annealed Delay-FiLM, and joint pilot-and-data intra-symbol ICI govern wideband delay-Doppler and severe-fading dynamics.
In downstream sparse-pilot ($S_p=4$) reception, leak-free evaluations establish substantial unseen-record BER reductions across all nested real-data budgets ($-3.14\text{ pp}$ at $K=5$, improving $10/10$ unseen recordings across every budget), approaching $K=40$ real-only BER within $+0.006\text{ pp}$ and surpassing its NMSE with one-eighth of the real records. UWA-Flow provides a fast, compact, and data-efficient foundation for average-performance wideband UWA channel simulation and neural receiver development.

\bibliographystyle{IEEEtran}
\bibliography{refs}

\end{document}